\def\submissionmode{arxiv}
\def\arxivmode{arxiv}
\def\reviewmode{review}
\def\titlepagemode{titlepage}
\ifx\submissionmode\reviewmode
  \PassOptionsToClass{doubleblind}{cas-sc}
\fi
\documentclass[a4paper,fleqn]{cas-sc}

\IfFileExists{stix.sty}{}{\usepackage{lmodern}}
\usepackage[authoryear,longnamesfirst]{natbib}
\usepackage{amsmath,amssymb}
\usepackage{booktabs}
\usepackage{xcolor}
\usepackage{tikz}
\usetikzlibrary{arrows.meta,positioning,shapes.geometric,fit,backgrounds}
\usepackage[ruled,linesnumbered,vlined]{algorithm2e}
\usepackage{enumitem}
\usepackage{multirow}
\usepackage{pifont}
\usepackage{threeparttable}
\usepackage{placeins} 
\usepackage{flafter}  
\usepackage{listings}
\lstdefinestyle{jsonstyle}{
  basicstyle=\ttfamily\scriptsize,
  breaklines=true,
  frame=single,
  columns=fullflexible,
  showstringspaces=false,
}

\newcommand{\framework}{AdaptivePQC}

\begin{document}
\let\WriteBookmarks\relax

\newcommand{\ManuscriptTitle}{AdaptivePQC: Human-centered adaptive cryptographic discovery for trustworthy post-quantum readiness assessment in cyber-physical systems}
\shorttitle{AdaptivePQC for cyber-physical systems}
\title[mode=title]{\ManuscriptTitle}

\ifx\submissionmode\reviewmode
  \shortauthors{}
\else
\providecommand{\PaperTitle}{AdaptivePQC: Human-centered adaptive cryptographic discovery for trustworthy post-quantum readiness assessment in cyber-physical systems}
\newcommand{\ShortTitle}{AdaptivePQC for CPS}
\newcommand{\JournalName}{Engineering Applications of Artificial Intelligence}
\newcommand{\SpecialIssueName}{Human-Centered and Trustworthy AI for Cybersecurity in Cyber-Physical Systems}

\newcommand{\FirstAuthorName}{Tran Viet Xuan Phuong}
\newcommand{\FirstAuthorEmail}{ptran@ualr.edu}
\newcommand{\FirstAuthorORCID}{0009-0008-2523-6382}

\newcommand{\SecondAuthorName}{Ishmam Solaiman}
\newcommand{\SecondAuthorEmail}{iasolaiman@ualr.edu}
\newcommand{\SecondAuthorORCID}{0009-0003-6703-0626}

\newcommand{\ThirdAuthorName}{Philip Huff}
\newcommand{\ThirdAuthorEmail}{pdhuff@ualr.edu}
\newcommand{\ThirdAuthorORCID}{0000-0003-0869-2147}

\newcommand{\AuthorNames}{\FirstAuthorName, \SecondAuthorName, and \ThirdAuthorName}
\newcommand{\CorrespondingAuthorName}{\FirstAuthorName{} and \ThirdAuthorName}
\newcommand{\CorrespondingAuthorEmail}{\FirstAuthorEmail, \ThirdAuthorEmail}

\newcommand{\AuthorInstitution}{Cyberspace Operations Research and Education (CORE) Center,
School of Computer and Information Sciences, University of Arkansas at Little Rock}
\newcommand{\CorrespondingAuthorAddress}{\AuthorInstitution, Little Rock, AR 72204, USA}

\newcommand{\AuthorContact}[3]{%
  #1\quad\texttt{#2}\quad\href{https://orcid.org/#3}{ORCID: #3}}
\newcommand{\AuthorContacts}{%
  \AuthorContact{\FirstAuthorName}{\FirstAuthorEmail}{\FirstAuthorORCID}\\
  \AuthorContact{\SecondAuthorName}{\SecondAuthorEmail}{\SecondAuthorORCID}\\
  \AuthorContact{\ThirdAuthorName}{\ThirdAuthorEmail}{\ThirdAuthorORCID}}

\newcommand{\AuthorCredits}{Conceptualization, Methodology, Software (deterministic
classification and scoring engine), Validation, Writing -- original draft,
Writing -- review \& editing}
\newcommand{\FirstAuthorCredits}{\AuthorCredits}
\newcommand{\SecondAuthorCredits}{} 
\newcommand{\ThirdAuthorCredits}{\AuthorCredits, Supervision}

\newcommand{\TitlePageCredits}{%
  \textbf{\FirstAuthorName.} \FirstAuthorCredits.%
  \ifdefempty{\SecondAuthorCredits}{}{%
    \par\noindent\textbf{\SecondAuthorName.} \SecondAuthorCredits.}%
  \par\noindent\textbf{\ThirdAuthorName.} \ThirdAuthorCredits.}

\newcommand{\FundingStatement}{This work is supported by the U.S.\ Department of Energy under Award Number DE-CR0000031.}

\newcommand{\RegisterAuthor}[3]{%
  \author[1]{#1}[orcid=#3]%
  \expandafter\ead\expandafter{#2}}

\newcommand{\RegisterAuthors}{%
  \expandafter\RegisterAuthor\expandafter{\FirstAuthorName}{\FirstAuthorEmail}{\FirstAuthorORCID}%
  \cormark[1]\credit{\FirstAuthorCredits}%
  \expandafter\RegisterAuthor\expandafter{\SecondAuthorName}{\SecondAuthorEmail}{\SecondAuthorORCID}%
  \ifdefempty{\SecondAuthorCredits}{}{\credit{\SecondAuthorCredits}}%
  \expandafter\RegisterAuthor\expandafter{\ThirdAuthorName}{\ThirdAuthorEmail}{\ThirdAuthorORCID}%
  \cormark[1]\credit{\ThirdAuthorCredits}%
  \affiliation[1]{organization={\AuthorInstitution},
    city={Little Rock}, state={AR}, country={USA}}%
  \cortext[1]{Corresponding authors.}}
  \ifx\submissionmode\titlepagemode
    \thispagestyle{empty}
    \hypersetup{pdfauthor={\AuthorNames}}
    \noindent{\Large\bfseries\raggedright \ManuscriptTitle\par}\bigskip
    \noindent{\large\AuthorNames\par}\medskip
    \noindent\CorrespondingAuthorAddress\par
    \medskip\noindent Corresponding authors: \CorrespondingAuthorName.\par
    \medskip\noindent\AuthorContacts\par
    \section*{Acknowledgement}
    \FundingStatement
    \section*{CRediT authorship contribution statement}
    \noindent\TitlePageCredits
    \par
  \else
    \ifx\submissionmode\arxivmode\else
      \GenericError{}{Unknown submission mode}{Use arxiv, review, or titlepage.}{Check line 2 of main.tex.}
    \fi
    \shortauthors{\AuthorNames}
    \RegisterAuthors
  \fi
\fi

\ifx\submissionmode\titlepagemode\else
\begin{abstract}
Operators of cyber-physical systems must plan migration from
quantum-vulnerable public-key cryptography with incomplete inventories
and limited visibility into vendor-managed equipment. We present
\framework{}, a human-centered framework for assessing readiness for
post-quantum cryptography. It proposes potentially missing assets and
services and asks operators about deployment and use. Operators can
answer without identifying cryptographic algorithms. The framework
distinguishes reported and observed facts from conditional inferences
and records unknown configurations as evidence gaps. Language models
support elicitation, extraction, harm analysis, and remediation
drafting. Deterministic rules classify cryptographic mechanisms, assess
harvest-now-decrypt-later exposure, and combine reviewed estimates of
operational impact, migration cost, and configuration-change risk. The
consequences of an incorrect claim determine the level of review, and
analysts review high-risk readiness profiles in five stages.
Source-level tests and a keyless replay of a synthetic electric-utility
case verify that unknown deployments remain evidence gaps, hybrid
configurations receive warnings, and fixed accepted inputs and rule
versions reproduce the same deterministic outputs. We describe a
protocol for evaluating inventory coverage, decision correctness,
analyst workload, trust calibration, and operational usefulness.
\end{abstract}

\begin{keywords}
human-centered AI \sep trustworthy AI \sep post-quantum cryptography \sep
cyber-physical systems \sep cryptographic inventory \sep
large language models \sep human-in-the-loop \sep critical infrastructure
\end{keywords}

\maketitle
\ifx\submissionmode\arxivmode
  \hypersetup{pdfauthor={\AuthorNames}}
  \pagestyle{plain}\thispagestyle{plain}
\fi

\section{Introduction}
\label{sec:introduction}

Public-key cryptography embedded in operational technology (OT),
industrial control systems, Internet-of-Things platforms, and enterprise
support services faces a strategic transition. Shor's algorithm threatens
the integer-factorization and discrete-logarithm assumptions underlying
RSA, finite-field Diffie--Hellman, elliptic-curve key establishment, and
classical digital signatures \citep{shor1997}. NIST has standardized
ML-KEM for key establishment and ML-DSA and SLH-DSA for digital
signatures \citep{fips203,fips204,fips205}, has set transition timelines
that deprecate 112-bit-security public-key algorithms after 2030 and
disallow them after 2035 \citep{nistir8547}, and together with
crypto-agility guidance \citep{cswp39} and migration playbooks
\citep{sp180038,cisaQuantum} emphasizes that organizations must
\emph{discover} where vulnerable cryptography is used before they can
plan migration. This discovery problem is acute in cyber-physical
systems (CPS): operational assets are long-lived, vendor trust is
distributed, communication paths are heterogeneous, and changes can
affect reliability, safety, and service continuity \citep{sp80082}.

A post-quantum readiness assessment therefore cannot begin and end with
an algorithm lookup table. An organization may know that it operates
substations, a supervisory control and data acquisition (SCADA)
platform, remote-access virtual private networks (VPNs), cloud
applications, and signed firmware, yet still lack a complete map from
those systems to protocols, certificates, keys, trust anchors, protected
information, and migration dependencies. Product defaults may differ
from deployed configurations; field devices may be unable to replace
embedded trust anchors; cloud and vendor services may control key
material; and analysts may not know a cipher suite when first
interviewed. Data crossing long-lived OT links can require decades of
confidentiality, exposing it to \emph{harvest-now, decrypt-later} (HNDL)
adversaries who record traffic today and decrypt it when quantum
capability arrives \citep{mosca2018}. Treating absent evidence as
evidence of safety would create a particularly dangerous
\emph{false-safe} outcome: confident, wrong migration priorities for
critical infrastructure.

These CPS properties are not merely background motivation; they shape
the assessment method. Long equipment lifetimes motivate explicit
questions about protected-data lifetime, migration lead time, vendor
support, and replacement windows. Embedded or immutable trust anchors
motivate evidence requests about certificate and firmware-verification
updateability. Distributed vendor control motivates key-custody and
roadmap questions rather than locally inferred answers. Operational
hazards require each cryptographic failure to be traced to safety,
reliability, and productivity consequences and require migration plans
to include staged rollout, maintenance windows, service validation, and
rollback.

Large language models (LLMs) can help bridge the vocabulary gap between
system owners and cryptographic specialists. They can ask focused
follow-up questions, normalize heterogeneous descriptions, and propose
plausible harm scenarios and implementation plans. Yet an LLM-only
assessment is unsuitable for security-critical decisions: generated
configurations may be unsupported, reasoning may vary between runs and
providers, and fluent text can conceal uncertainty
\citep{ji2023,weidinger2022,greshake2023}. Human-centered AI similarly
requires more than placing a person at the end of an automated pipeline:
effective oversight requires appropriate timing, contestability,
recoverability from model errors, and a clear distribution of
responsibility between model, software, and analyst
\citep{amershi2019,shneiderman2020,leesee2004}.

This paper presents \framework{}, a stateful human-centered framework
for adaptive cryptographic discovery and post-quantum migration decision
support in CPS. The framework begins with a short organizational
description and optional architecture evidence. It first proposes
potentially missing systems and services, asks the operator to label each
as deployed, likely deployed, unknown, or not deployed, and then asks
operational questions about products, users, protected information,
trust ownership, and service consequences. These answers allow the
model to infer candidate cryptographic functions and configurations
without requiring the operator to know algorithm names. Every inference
remains distinguishable from reported or observed evidence and carries
assumptions, confidence, and a verification need; product defaults are
used only to form hypotheses, never to establish the deployed state.

Responsibility is deliberately divided rather than assigned wholly to
either generation or rules. Language models perform contextual
elicitation, typed extraction, harm-scenario proposals, and
implementation-oriented remediation drafting. Deterministic modules
validate and normalize accepted artifacts; classify classical, hybrid,
post-quantum, deprecated, and unknown configurations; compute HNDL;
apply transparent aggregation and priority rules; derive deduplicated
issues; and prevent unknown configurations from being labeled safe.
Human analysts validate the organization-specific facts, scenarios, and
operational feasibility through five grouped review stages with accept,
correct, reject, unsupported, evidence-request, and escalation actions.
Reviewer-requested revision re-invokes only affected generative sections,
after which deterministic sections are recomputed from the revised
state. The accepted output is both a machine-readable audit artifact and
a management-oriented dashboard that places security urgency alongside
migration cost, interoperability, service degradation, and rollback
risk.

The framework is implemented as a typed state graph \citep{langgraph}
with schema-validated artifacts, bounded interviews, batched structured
generation, deterministic fallbacks, and machine- and human-readable
reports. A keyless replay fixture freezes the accepted generative
artifacts of a representative electric-utility case and verifies the
deterministic classification, scoring, aggregation, and review-routing
properties without model access. Detailed systems and protocols are
reported in the case-study section rather than enumerated here.

\paragraph{Contributions}
The main insights and contributions of this study are summarized as
follows.
\begin{enumerate}[label=(\arabic*),leftmargin=*]
\item \textbf{Adaptive cryptographic discovery for CPS.} A stateful
interview proposes missing assets and services, collects operator status
labels and operational evidence, and converts sparse descriptions into
typed systems, dependencies, and cryptographic deployments while
preserving facts, inferences, assumptions, confidence, verification
needs, and unknowns.
\item \textbf{A trustworthy hybrid reasoning boundary.} LLMs handle
contextual elicitation and reviewed drafting, while deterministic modules
handle schema and referential validation, quantum-vulnerability status,
tri-state unknown preservation, HNDL by Mosca's inequality with migration
lead time, and aggregation of accepted impact, priority, cost, and
change-risk inputs.
\item \textbf{Human-centered staged governance.} Five semantic review
stages expose the right artifact at the right time. Generated outputs are
decomposed into claim units, and the downstream consequence of an
incorrect or unsupported claim determines validation, sampling, full
review, or escalation; related high-risk claims are grouped to reduce
fatigue without hiding their underlying values.
\item \textbf{Risk-aware migration decision support.} The framework
combines organizational harm, quantum exposure, dependency centrality,
implementation cost, service-degradation risk, interoperability, and
rollback difficulty in an auditable portfolio view.
\item \textbf{An implementation, verified trust properties, and a
reproducible evaluation protocol.} We provide the graph architecture,
typed artifact model, algorithms, source-level validation, a
keyless replay that freezes accepted generative artifacts and checks the
deterministic trust properties on the produced profile, and a benchmark
and human-evaluation plan for CPS domains.
\end{enumerate}

The remainder of the paper is organized as follows.
Section~\ref{sec:related} reviews PQC migration, CPS security, and
human-centered trustworthy AI. Section~\ref{sec:problem} defines the
problem, trust model, and design requirements. Section~\ref{sec:framework}
presents the graph architecture and typed artifacts.
Section~\ref{sec:methods} defines the deterministic risk and PQC
methods. Section~\ref{sec:review} describes staged human review.
Section~\ref{sec:prototype} details the prototype.
Section~\ref{sec:evaluation} specifies the evaluation methodology, and
Section~\ref{sec:validation} reports preliminary engineering validation
and the synthetic utility case. Sections~\ref{sec:discussion}
and~\ref{sec:limitations} discuss implications and limitations before
Section~\ref{sec:conclusion} concludes.

\section{Related Work}
\label{sec:related}

\subsection{Post-quantum transition and cryptographic discovery}
Shor's algorithm solves integer factorization and discrete logarithms in
polynomial time on a sufficiently capable quantum computer
\citep{shor1997}, while Grover's algorithm gives a quadratic speedup for
unstructured search and motivates larger symmetric parameters rather
than replacement \citep{grover1996}. Timeline uncertainty does not
remove the migration obligation, because cryptographic systems have long
replacement cycles and adversaries can retain ciphertext for later
decryption; Mosca's inequality captures the strategic problem
\citep{mosca2018}. NIST's first PQC standards specify ML-KEM, ML-DSA,
and SLH-DSA \citep{fips203,fips204,fips205}; transition guidance
identifies vulnerable standards and successors \citep{nistir8547};
hybrid key establishment such as X25519\-MLKEM768 is being standardized
for TLS \citep{ietfHybrid}; and crypto-agility guidance stresses the
capability to replace algorithms across protocols, applications,
software, hardware, firmware, and infrastructure while preserving
operations \citep{cswp39,bsi2020}. These documents make discovery a
first-class concern \citep{sp180038,cisaQuantum}, increasingly
formalized as a cryptographic bill of materials \citep{cyclonedx}.
Available discovery efforts rely on scanners, certificate repositories,
configuration exports, or manually maintained inventories. Such evidence
is valuable but incomplete for many CPS environments: dedicated links,
serial gateways, embedded trust anchors, offline engineering
workstations, and vendor-managed firmware signing may not be observable
from central scans, and empirical PQC studies document the performance
and integration costs that make CPS migration slow
\citep{sikeridis2020,paul2022}. \framework{} treats automated evidence
as one input to an interactive evidence-acquisition process rather than
assuming a complete machine-readable inventory already exists.

\subsection{Cyber-physical and operational-technology constraints}
OT directly monitors or changes physical processes; NIST SP~800-82
emphasizes that OT security must address performance, reliability, and
safety in addition to conventional CIA objectives \citep{sp80082}, and
sector standards define zones, conduits, and communication protections
\citep{iec62443,iec62351,humayed2017}. These properties affect PQC
migration in at least four ways, and each constraint motivates a design
choice in \framework{}. First, vulnerable cryptography may be embedded
in firmware, secure-boot roots, or device identity that cannot be
updated in place; the interview therefore asks about equipment lifetime,
firmware support, certificate replacement, and trust-anchor updateability,
and the remediation stage distinguishes firmware upgrades from hardware
replacement. Second, trust chains cross organizational boundaries:
vendors may own firmware-signing keys and cloud providers may manage
cryptographic boundaries; the evidence model therefore records key
custody, source type, vendor responsibility, roadmap availability, and
verification needs. Third, a security upgrade can itself create
operational risk through failed negotiation, enlarged certificates,
increased computation, trust-store incompatibility, or difficult
rollback; migration recommendations therefore include staging,
interoperability tests, maintenance windows, service validation, and
rollback. Fourth, risk must be expressed as organizational harm forged
telemetry, delayed restoration, unsafe switching, compromised
firmware rather than an isolated statement that ``RSA is vulnerable'';
the harm model therefore traces cryptographic failure through the
affected CPS function to safety, reliability, and productivity (SRP)
consequences.

Configuration evidence also requires caution. Empirical analysis of
HTTPS deployments shows that operator-managed systems frequently diverge
from secure cloud-provider configurations and that software defaults can
remain suboptimal or insecure \citep{simoiu2021https}. A product name or
documented default is therefore useful as a question-generating prior,
but it is not evidence of a deployed algorithm or key size. \framework{}
uses defaults only to formulate hypotheses and evidence requests, keeps
inferred values distinct from verified facts, and preserves the
configuration as unknown until deployment-specific evidence is supplied.

\subsection{LLMs for cybersecurity and their failure modes}
LLMs have been applied to vulnerability detection, penetration-testing
assistance, log triage, and threat-intelligence extraction
\citep{ferrag2024,motlagh2024}, and agentic frameworks orchestrate LLM
calls with tools and state machines \citep{langgraph}. Hallucination
remains a systematic concern \citep{ji2023}, generated security advice
can overstate product defaults or collapse uncertainty
\citep{weidinger2022}, adversarial text embedded in analyzed content can
steer models \citep{greshake2023}, and behavior shifts across providers
and versions \citep{owaspllm}. \framework{} therefore follows a
responsibility-partition strategy (Figure~\ref{fig:partition}): the LLM
handles open-ended context, deterministic code handles security-critical
classification and aggregation, and analysts validate the artifacts that
require organizational knowledge.

\subsection{Human-centered and trustworthy AI}
Human-centered AI research argues that intelligent systems should
support human goals, communicate limitations, enable correction, and
preserve meaningful authority
\citep{amershi2019,shneiderman2020,horvitz1999,nistai200}. Trust should
be calibrated rather than maximized: both disuse and misuse of
automation create harm \citep{leesee2004,parasuraman1997}, and
human-in-the-loop learning formalizes when to ask the human
\citep{wu2022}. The NIST AI Risk Management Framework organizes these
concerns across govern, map, measure, and manage functions
\citep{nistairmf}, and its generative-AI profile highlights
confabulation, data leakage, overreliance, and opaque provenance
\citep{nistai600}.

\subsection{Explainability, evidence, and review}
Post-hoc explanation methods such as LIME help users interpret
predictions \citep{lime2016}, but \framework{} is not a predictive
classifier explainable through feature attribution alone: its outputs
are compound claims about systems, cryptography, harm, and migration
feasibility. Explainability is therefore implemented through
provenance-bearing artifacts evidence, assumptions, source type,
confidence, unresolved fields, deterministic rationale, and reviewer
decisions. Prior work shows that explanations and confidence displays
can influence reliance without improving decision quality
\citep{bansal2021,lai2023}; this motivates staged review aligned with
semantic boundaries rather than a single final ``approve report''
action.

\subsection{Research gap}
Existing PQC guidance establishes algorithms and urgency; CPS guidance
establishes operational constraints; and human-centered AI establishes
interaction principles. The missing engineering link is a reproducible
workflow that (i) discovers cryptographic uses when inventories are
incomplete, (ii) preserves uncertainty rather than creating false
safety, (iii) combines technical exposure with organizational harm,
(iv) estimates the cost and operational risk of change, and (v) gives
analysts structured authority over intermediate artifacts.
Table~\ref{tab:paradigms} summarizes this gap and the scope of
\framework{}.

\begin{table*}[pos=tbp]
\centering
\footnotesize
\caption{Comparison of common assessment approaches with \framework{}.
``\ding{51}'' = explicit support, ``P'' = partial or external,
``\ding{55}'' = absent.}
\label{tab:paradigms}
\begin{tabular}{@{}lcccccc@{}}
\toprule
Approach &
\begin{tabular}{@{}c@{}}Adaptive\\interview\end{tabular} &
\begin{tabular}{@{}c@{}}Evidence/\\unknowns\end{tabular} &
\begin{tabular}{@{}c@{}}Deterministic\\PQC\end{tabular} &
\begin{tabular}{@{}c@{}}CPS\\harm\end{tabular} &
\begin{tabular}{@{}c@{}}Change\\risk\end{tabular} &
\begin{tabular}{@{}c@{}}Human\\stages\end{tabular}\\
\midrule
Static questionnaire & \ding{55} & P & \ding{55} & P & \ding{55} & \ding{55}\\
Network/certificate scanner & \ding{55} & \ding{51} & P & \ding{55} & \ding{55} & \ding{55}\\
One-shot LLM report & \ding{55} & P & \ding{55} & \ding{51} & \ding{51} & \ding{55}\\
PQC lookup/migration guide & \ding{55} & \ding{55} & \ding{51} & \ding{55} & P & \ding{55}\\
\framework{} (proposed) & \ding{51} & \ding{51} & \ding{51} & \ding{51} & \ding{51} & \ding{51}\\
\bottomrule
\end{tabular}

\smallskip
\parbox{.92\linewidth}{\scriptsize Note: the proposed framework combines
the adaptivity and judgment of expert-led assessment with the
scalability of automation, the reproducibility of deterministic
analysis, and staged human authority over intermediate artifacts.}
\end{table*}

\section{Problem Formulation, Trust Model, and Design Requirements}
\label{sec:problem}\label{sec:trustmodel}

\subsection{Assessment objects}
Let an organization be represented by a set of systems $S$ and directed
dependency relationships $D \subseteq S \times S$. A system is a
management-relevant asset or service, such as a SCADA server, VPN
gateway, substation fleet, PKI, cloud application, database, or firmware
supply chain, with typed attributes (identifier, name, type, purpose,
zone, Internet exposure, vendor) and provenance lists. Candidate systems
proposed during discovery carry an operator status in
$\{\textsf{deployed},\textsf{likely\_deployed},\textsf{unknown},
\textsf{not\_deployed}\}$: deployed items enter the verified inventory,
likely deployed items remain provisional and require evidence, unknown
items remain unresolved, and not-deployed items are retained in the
audit trail but excluded from later analysis. A
\emph{cryptographic deployment} $c \in C$ is a use-specific record
attached to one system not necessarily a physical device identifying
a scenario, protocol, cryptographic functions, algorithm fields that
each admit the distinguished value $\bot$ (\emph{unknown}), key
management, evidence, assumptions, and confidence. One system can
produce multiple deployments; a PKI, for example, can support server
authentication, device certificates, and code signing.

For each deployment the assessment identifies the applicable protection
dimensions $X_c\subseteq\{C,I,A\}$. An LLM proposes concrete loss
scenarios only for dimensions supported by a causal chain from the
cryptographic function to CPS harm; a human reviews applicability and
impact, and deterministic code aggregates the accepted ratings.
Quantum exposure is a separate deterministic artifact with status
one of \textsf{vulnerable}, \textsf{not\_\allowbreak vulnerable},
\textsf{post\_\allowbreak quantum}, \textsf{hybrid}, or
\textsf{unknown} and a tri-state vulnerability verdict
$\{\mathrm{true}, \mathrm{false}, \bot\}$. A remediation recommendation
maps affected components to target controls and augments the mapping
with implementation steps, preconditions, owner, verification, rollback,
cost estimate, and configuration-change risk. The \emph{reviewer} is the
accountable human operator; reviewer decisions are final, and no
downstream component may override accepted content.

\subsection{Evidence and epistemic status}
\label{sec:epistemic}
The framework distinguishes four epistemic sources:
\begin{enumerate}[leftmargin=*]
\item \emph{Reported evidence}: information explicitly supplied by an
analyst or imported artifact.
\item \emph{Observed evidence}: configuration exports, certificates,
product data, or other machine-readable facts.
\item \emph{Inference}: a model-generated hypothesis based on product,
protocol, or organizational context.
\item \emph{Unknown}: a required field for which no defensible value is
available.
\end{enumerate}
Each inferred value carries the operational observations that motivated
it, explicit assumptions, confidence, and a verification action. A
product default can guide the next question or suggest a conditional
finding, but is never promoted to verified evidence merely because it is
plausible. In particular,
$\textsf{unknown} \neq \textsf{not\_\allowbreak vulnerable}$: a TLS,
VPN, SSH, PKI, or firmware-signing use with unknown public-key
parameters remains unknown and generates an evidence-gap issue. This
invariant (formalized in \ref{app:invariant}) prevents the absence of
data from being interpreted as a clean bill of health.

\subsection{Adversary, failure, and reproducibility model}
The assessment does not attempt to prove that an LLM is non-malicious.
It assumes that generated content may be incomplete, inconsistent,
unsupported, or steered by adversarial text embedded in analyzed inputs
\citep{greshake2023}, and that operator input may contain mistakes or
contradictions. These risks are addressed through typed outputs,
explicit unknowns, deterministic validation, bounded generation,
reviewer intervention, and audit logging; the LLM receives no authority
to authorize changes, access production systems, or execute remediation.
The security adversary of interest includes a future quantum-capable
actor and present-day actors who collect long-lived ciphertext.
Operational harm can also arise from migration itself an incompatible
certificate chain, failed VPN negotiation, increased resource demand, or
inadequate rollback so the framework evaluates both the risk of
retaining vulnerable cryptography and the risk of changing it. Because
harm scenarios, inferred configurations, and remediation narratives are
generated, the complete live workflow is not deterministic and may vary
across runs, models, or providers. The reproducibility claim is scoped
to the rule-governed components: for identical accepted relevant inputs
and identical rule, prompt-schema, and normalization versions, schema
validation, referential checks, algorithm classification, tri-state
unknown handling, HNDL, scoring, high-watermark aggregation, issue
deduplication, fallbacks, and dashboard totals produce identical
outputs. The keyless replay freezes accepted generative artifacts so
that these deterministic transformations can be tested independently of
model variability.

\subsection{Claim-level consequence and review risk}
\label{sec:claimreview}
Generated candidate artifacts are decomposed into reviewable claims:
entities, relationships, classifications, scores, rationales,
assumptions, evidence links, and recommendations. A claim records its
artifact path, proposed value, evidence status, uncertainty, referenced
identifiers, and an optional semantic group. The review engine asks a
consequence-oriented question: 
\emph{what would happen if this claim were incorrect, incomplete, or
unsupported?} It evaluates nine policy factors impact of error,
reversibility, degree of inference, evidence availability, downstream
use, required expertise, automation level, data sensitivity, and
ambiguity or novelty and permits a claim-specific override when the
local consequence differs from the task default. Validation failures,
gold-standard mismatches when available, and benchmark reliability can
raise the route.

The resulting low/medium/high level determines review intensity
(Table~\ref{tab:claimrouting}). Low-risk claims receive automated schema,
referential, and audit checks and may be accepted without a card.
Medium-risk claims receive the same checks and deterministic sampling
(10\% by default), with exceptions always routed to a reviewer.
High-risk claims receive full human review; the graph includes an expert
adjudication and correction path. In the present PQC profile, the five
semantic claim groups are all high risk because mistakes can redirect
security investment, affect CPS operations, or create a false-safe
conclusion. The interface groups closely related atomic paths into five
cards to control workload, but preserves the underlying values,
evidence, paths, and audit records for drill-down.

\begin{table}[pos=tbp]
\centering
\footnotesize
\caption{Consequence-based claim routing used by the shared review
engine. Validation exceptions can always raise the route.}
\label{tab:claimrouting}
\begin{tabular}{@{}p{1.15cm}p{2.70cm}p{3.50cm}@{}}
\toprule
Risk & Typical downstream consequence & Validation and human review\\
\midrule
Low & Cosmetic or locally reversible; little downstream effect & Automated validation and audit; no card unless an exception occurs\\
Medium & Could mislead analysis or create meaningful rework & Automated validation plus deterministic sampling; sampled and exceptional claims reviewed\\
High & Could affect security, safety, operations, compliance, procurement, or mission decisions & Full review with rationale; correction, evidence request, rejection, escalation, and expert adjudication paths\\
\bottomrule
\end{tabular}
\end{table}

\subsection{Design requirements}
\label{sec:requirements}
The implementation is guided by the following requirements.
\begin{description}[leftmargin=*,style=unboxed]
\item[R1 -- Progressive elicitation.] Begin with language familiar to
system owners and ask focused questions based on gaps, rather than
requiring an expert-complete cryptographic inventory at the outset.
\item[R2 -- Typed, composable artifacts.] Each stage emits a validated
object that can be reviewed, revised, saved, or consumed by later
graphs.
\item[R3 -- Security-semantic determinism.] Algorithm classification,
unknown handling, HNDL, high-watermark calculations, and summary
aggregation are implemented in code once their organization-specific
inputs have been accepted; contextual scenarios and remediation drafts
remain generative and reviewed.
\item[R4 -- Meaningful human authority.] Analysts can accept, correct,
reject, request evidence, mark unsupported claims, or escalate at
semantically coherent stages.
\item[R5 -- Auditability.] Evidence, assumptions, confidence, formula
outputs, issue identifiers, revision instructions, and accepted
artifacts are reconstructable.
\item[R6 -- Operational feasibility.] Remediation includes
implementation, testing, maintenance-window, interoperability,
service-degradation, and rollback considerations.
\item[R7 -- Graceful uncertainty.] Missing evidence leads to unknown
classifications and evidence-collection actions, not fabricated
certainty or silent omission.
\item[R8 -- Scalable structured generation.] Large deployment sets are
partitioned into bounded batches so that one oversized model call does
not block the workflow.
\item[R9 -- Consequence-proportionate review.] Candidate outputs are
decomposed into claims whose downstream consequence determines
validation, sampling, review, and escalation intensity.
\end{description}

\subsection{Trustworthiness claims}
\framework{} does not claim that an LLM's narrative is intrinsically
trustworthy. The claim is narrower: the architecture makes specific
failure modes visible and constrains their impact. Table~\ref{tab:controls}
summarizes the system of controls.

\begin{table*}[pos=tbp]
\centering
\footnotesize
\caption{Trustworthiness objectives and corresponding controls.}
\label{tab:controls}
\begin{tabular}{@{}p{2.1cm}p{4.6cm}p{7.6cm}@{}}
\toprule
Objective & Principal risk & Framework control\\
\midrule
Validity & Unsupported configuration or harm claim & Claim extraction, evidence/assumption fields, unknown state, consequence-based review\\
Reliability & Provider variability and malformed output & Schema validation, bounded retries, deterministic normalization\\
Safety & False-safe PQC conclusion & Explicit unknown status; only verified applicable fields imply safety\\
Transparency & Fluent conclusion without rationale & Typed rationale, affected components, formula outputs, issue IDs\\
Human agency & Automation bias or rubber-stamping & Risk-proportional routing, stage-specific questions, correction/evidence/escalation decisions\\
Resilience & Large structured request times out & Per-stage batching, stable merging, deterministic fallbacks\\
Accountability & Cannot reconstruct accepted report & Stateful graph, review audit data, versioned final artifact\\
Privacy & Sensitive architecture leaks through prompts or logs & Deployment guidance for redaction, local providers, retention controls\\
\bottomrule
\end{tabular}
\end{table*}

\section{\framework{} Framework}
\label{sec:framework}\label{sec:architecture}\label{sec:method}

\subsection{Stateful graph architecture}
The workflow is implemented as a directed state graph whose nodes
operate over a shared typed state. Figure~\ref{fig:pipeline} shows the
pipeline, Figure~\ref{fig:partition} the responsibility partition, and
Table~\ref{tab:stages} the principal stages. The graph begins by
collecting an organization description, optional inventory or
architecture evidence, and a planning horizon. The adaptive interview
proposes missing systems and services, collects operator deployment
status labels and operational answers, and builds a verified system
inventory and dependency graph. It then infers conditional
cryptographic deployments, assesses applicable organizational harm,
classifies quantum exposure, recommends remediation, derives issues,
builds a decision dashboard and executive summary, and enters a
consequence-based five-stage review. Accepted output is serialized as a
versioned readiness profile; a revision request routes back to profile
extraction after corrections are applied.

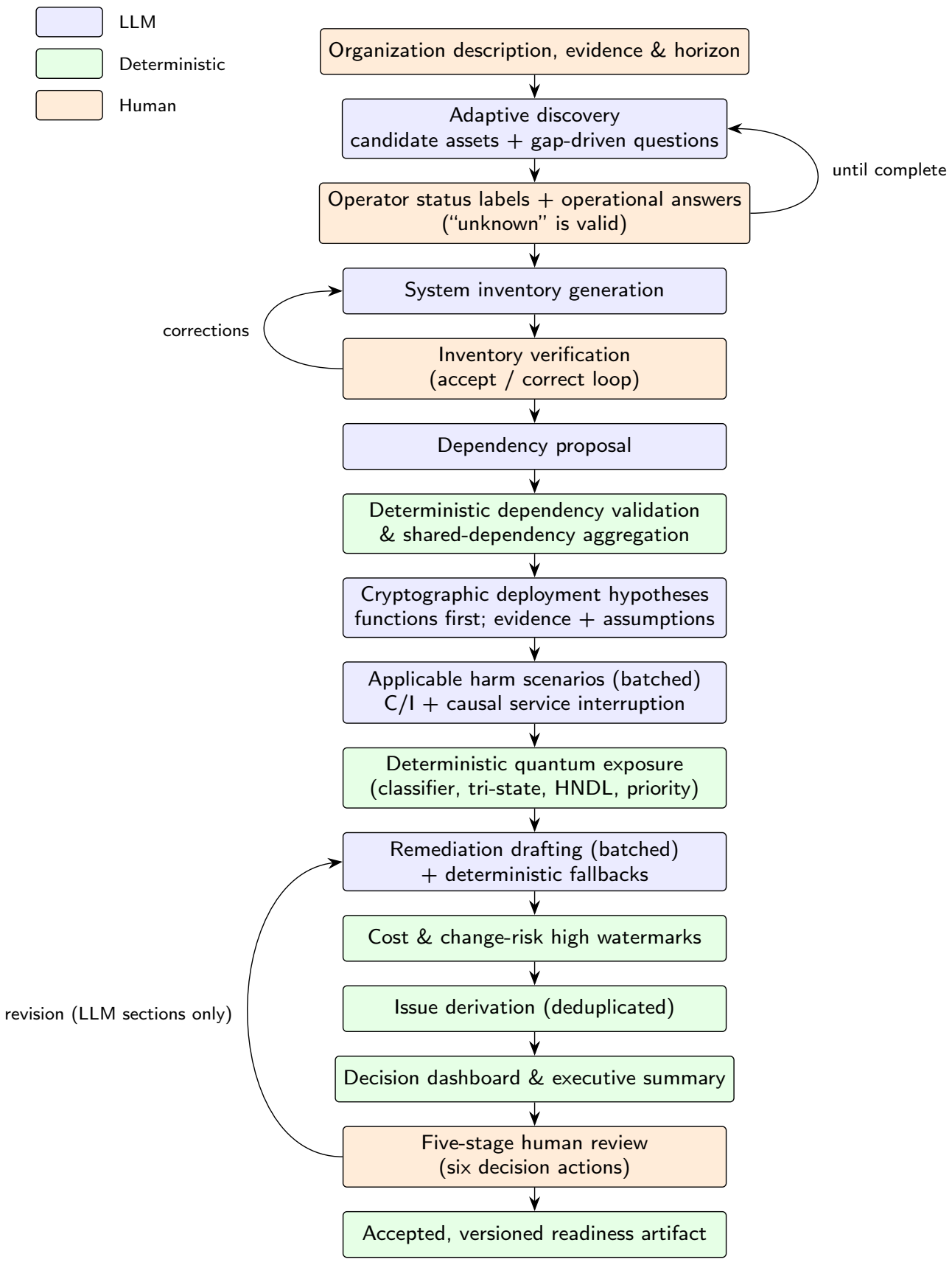
\begin{figure}[pos=tbp]
\centering
\resizebox{86mm}{!}{%
\begin{tikzpicture}[
  node distance=3.2mm,
  stage/.style={draw, rounded corners=1.5pt, minimum width=52mm,
    minimum height=6.2mm, align=center, font=\footnotesize},
  llm/.style={stage, fill=blue!8},
  det/.style={stage, fill=green!10},
  hum/.style={stage, fill=orange!15},
  arr/.style={-{Stealth[length=2mm]}}]
\node[hum] (org) {Organization description, evidence \& horizon};
\node[llm, below=of org] (quest) {Adaptive discovery\\candidate assets + gap-driven questions};
\node[hum, below=of quest] (ans) {Operator status labels + operational answers\\(``unknown'' is valid)};
\node[llm, below=of ans] (inv) {System inventory generation};
\node[hum, below=of inv] (verify) {Inventory verification\\(accept / correct loop)};
\node[llm, below=of verify] (dep) {Dependency proposal};
\node[det, below=of dep] (shared) {Deterministic dependency validation\\\& shared-dependency aggregation};
\node[llm, below=of shared] (crypto) {Cryptographic deployment hypotheses\\functions first; evidence + assumptions};
\node[llm, below=of crypto] (impact) {Applicable harm scenarios (batched)\\C/I + causal service interruption};
\node[det, below=of impact] (exposure) {Deterministic quantum exposure\\(classifier, tri-state, HNDL, priority)};
\node[llm, below=of exposure] (rem) {Remediation drafting (batched)\\+ deterministic fallbacks};
\node[det, below=of rem] (cost) {Cost \& change-risk high watermarks};
\node[det, below=of cost] (issues) {Issue derivation (deduplicated)};
\node[det, below=of issues] (exec) {Decision dashboard \& executive summary};
\node[hum, below=of exec] (review) {Five-stage human review\\(six decision actions)};
\node[det, below=of review] (artifact) {Accepted, versioned readiness artifact};
\foreach \a/\b in {org/quest, quest/ans, ans/inv, inv/verify, verify/dep,
  dep/shared, shared/crypto, crypto/impact, impact/exposure, exposure/rem,
  rem/cost, cost/issues, issues/exec, exec/review, review/artifact}
  \draw[arr] (\a) -- (\b);
\draw[arr] (ans.east) .. controls +(14mm,0) and +(14mm,0) .. (quest.east)
  node[midway, right=1mm, font=\scriptsize] {until complete};
\draw[arr] (verify.west) .. controls +(-14mm,0) and +(-14mm,0) .. (inv.west)
  node[midway, left=1mm, font=\scriptsize] {corrections};
\draw[arr] (review.west) .. controls +(-17mm,0) and +(-17mm,-2mm) .. (rem.west)
  node[midway, left=1mm, font=\scriptsize] {revision (LLM sections only)};
\node[draw, rounded corners=1.5pt, fill=blue!8, minimum width=9mm, minimum height=4mm]
  (l1) at ([xshift=-34mm,yshift=4mm]org.west) {};
\node[right=1mm of l1, font=\scriptsize] {LLM};
\node[draw, rounded corners=1.5pt, fill=green!10, minimum width=9mm, minimum height=4mm,
  below=1.5mm of l1] (l2) {};
\node[right=1mm of l2, font=\scriptsize] {Deterministic};
\node[draw, rounded corners=1.5pt, fill=orange!15, minimum width=9mm, minimum height=4mm,
  below=1.5mm of l2] (l3) {};
\node[right=1mm of l3, font=\scriptsize] {Human};
\end{tikzpicture}}
\caption{End-to-end \framework{} workflow. Language models (blue) elicit
and draft; deterministic modules (green) validate, classify, score, and
aggregate; humans (orange) steer and retain review authority. Product
defaults may seed hypotheses but cannot establish deployed
configurations. Reviewer-requested revision re-invokes only affected
generative sections, after which deterministic sections are recomputed
from state.}
\label{fig:pipeline}
\end{figure}

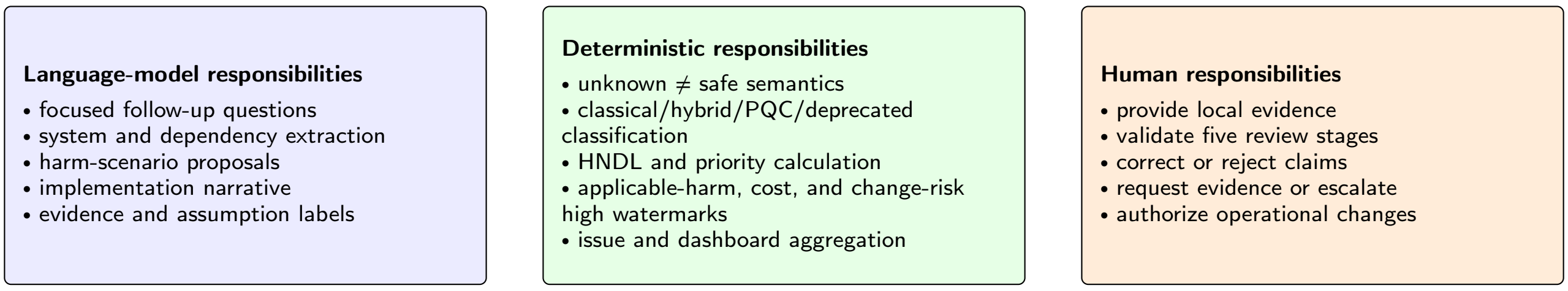
\begin{figure*}[pos=tbp]
\centering
\begin{tikzpicture}[
  box/.style={draw, rounded corners=2pt, minimum width=52mm, minimum height=30mm,
    align=left, font=\scriptsize, text width=48mm}]
\node[box, fill=blue!8] (l) {\textbf{Language-model responsibilities}\\[1mm]
$\bullet$ focused follow-up questions\\
$\bullet$ system and dependency extraction\\
$\bullet$ harm-scenario proposals\\
$\bullet$ implementation narrative\\
$\bullet$ evidence and assumption labels};
\node[box, fill=green!10, right=6mm of l] (d) {\textbf{Deterministic responsibilities}\\[1mm]
$\bullet$ unknown $\neq$ safe semantics\\
$\bullet$ classical/hybrid/PQC/deprecated classification\\
$\bullet$ HNDL and priority calculation\\
$\bullet$ applicable-harm, cost, and change-risk high watermarks\\
$\bullet$ issue and dashboard aggregation};
\node[box, fill=orange!15, right=6mm of d] (h) {\textbf{Human responsibilities}\\[1mm]
$\bullet$ provide local evidence\\
$\bullet$ validate five review stages\\
$\bullet$ correct or reject claims\\
$\bullet$ request evidence or escalate\\
$\bullet$ authorize operational changes};
\end{tikzpicture}
\caption{Responsibility partition across language-model, deterministic,
and human components.}
\label{fig:partition}
\end{figure*}

\begin{table*}[pos=tbp]
\centering
\footnotesize
\caption{Principal graph stages and responsibilities.}
\label{tab:stages}
\begin{tabular}{@{}p{3.4cm}p{6.2cm}p{4.6cm}@{}}
\toprule
Stage & Responsibility & Primary mechanism\\
\midrule
Collect organization input & High-level description, evidence, horizon & Human input\\
Propose candidates and questions & Suggest missing assets/services; select focused gaps and stop condition & LLM + structured output\\
Label and verify candidates & Mark deployed, likely deployed, unknown, or not deployed; answer operational questions & Human input\\
Build system inventory & Normalize systems, vendors, zones, status, evidence, and assumptions & LLM + schema; human verify/correct loop\\
Build dependency graph & Infer and validate trust/transport/service links & LLM + deterministic checks\\
Identify crypto configurations & Infer functions from operations; conditionally infer fields with verification needs & LLM + provenance + placeholders\\
Assess business impact & Generate applicable C/I harms and causal service-interruption effects & Batched LLM + deterministic high watermark\\
Analyze quantum exposure & Classify status, tri-state verdict, HNDL, priority & Deterministic code\\
Recommend remediation & Draft implementation, cost, and change risk & Batched LLM + fallback + scoring\\
Derive issues, dashboard, summary & Deduplicate findings/barriers; rank portfolio; expose gaps & Deterministic code\\
Review and acceptance & Five grouped cards, six actions, revision loop & Human + review policies\\
\bottomrule
\end{tabular}
\end{table*}

\subsection{Adaptive interview}
Each follow-up batch is a typed object containing a completion flag, a
completeness rationale, zero or more candidate assets/services, and zero
or more questions. A candidate carries a proposed name, category,
rationale, and the evidence gap it would resolve. The operator labels it
\textsf{deployed}, \textsf{likely\_deployed}, \textsf{unknown}, or
\textsf{not\_deployed}; a question carries an identifier, text,
rationale, and category (system, application, network, data,
cryptography, vendor, operations). Candidate proposals help an operator
recognize omissions from minimal input without forcing the model to
assert that the asset exists. The rationale makes the system's
information need visible an explanation-by-construction that supports
calibrated reliance \citep{amershi2019}.

The bounded loop is shown in Algorithm~\ref{alg:interview}. The
interaction is intentionally progressive: early questions use
system-owner vocabulary (products, remote access, protected data,
vendor connections, operational consequences). Operational answers are
then used to infer the cryptographic \emph{function} for example,
server authentication, tunnel key establishment, firmware integrity, or
backup confidentiality before asking for specific algorithms or key
sizes. An operator can therefore contribute useful evidence without
knowing cryptographic names. If a detail is not known, ``unknown'' is a
valid answer and becomes an evidence gap rather than an invitation to
guess.

\begin{algorithm}[tbp]
\footnotesize
\caption{Bounded adaptive interview}
\label{alg:interview}
\KwIn{organization description $o$, supporting evidence $e$, maximum
rounds $R$}
$H \leftarrow [\,]$ \tcp*{question--answer history}
\For{$r = 1$ \KwTo $R$}{
  $(P,Q,z) \leftarrow \textsc{LLMDiscover}(o, e, H)$\;
  \If{$z=\mathit{complete}$ \textbf{and} $P=\emptyset$ \textbf{and} $Q=\emptyset$}{\textbf{break}\;}
  $\sigma \leftarrow \textsc{HumanStatus}(P)$
  \tcp*{deployed / likely / unknown / not deployed}
  $a \leftarrow \textsc{HumanAnswer}(Q)$\;
  append $(P,\sigma,Q,a)$ to $H$\;}
\KwOut{$H$}
\end{algorithm}

\subsection{System and dependency inventory}
A system record contains identifier, name, type, purpose, location or
security zone, Internet exposure, vendor, deployment status, evidence,
and assumptions. Explicitly deployed candidates enter the inventory as
reported facts. Likely deployed candidates enter provisionally with an
inference label and verification action; unknown candidates remain in
the unresolved set; not-deployed candidates are excluded from analysis
but retained in the interview audit record. Before any analysis, the
discovered inventory is presented to the operator for verification:
acceptance proceeds, and corrections are applied by a revision node and
re-verified, making discovery \emph{propose, identify, and verify}
rather than generate-and-hope. The
dependency graph records directed edges where a source system depends on
a target for authentication, certificate trust, key management,
transport, data flow, cloud service, vendor service, firmware supply
chain, or shared infrastructure. The LLM proposes edges, but code
validates them: relationships with unknown identifiers or
self-dependencies are discarded and recorded as unresolved, and shared
dependencies are computed from validated incoming relationships (a
target used by at least two assessed systems is marked shared). This
avoids accepting an unsupported ``shared'' label merely because it was
generated; PKI, identity, VPN, cloud, and firmware-signing services
often emerge as shared dependencies and receive additional
migration-priority weight.

\subsection{Cryptographic deployment inventory}
A system inventory is not yet a cryptographic inventory. \framework{}
creates one or more deployment records per applicable use
(Figure~\ref{fig:artifacts}); each contains scenario and application or
product; cryptographic functions (key establishment, authentication,
signature, symmetric encryption, hashing/MAC, public-key encryption,
key management); protocol and per-function algorithm fields; and source
type, confidence, evidence, assumptions, verification needs, and
unresolved configurations. The inference sequence is function-first:
operator statements such as ``vendor maintenance uses a VPN through a
jump host'' establish remote authentication and protected transport even
when the operator cannot name IKE groups or certificate algorithms. The
model may then propose conditional algorithm hypotheses from product,
version, and deployment context, but those values remain
\textsf{inferred}, never \textsf{observed}. Empirical HTTPS work shows
that defaults vary across software, operating-system packages, and cloud
providers and can remain suboptimal \citep{simoiu2021https}; accordingly,
a product default can determine what evidence to request but cannot by
itself establish the deployed configuration.

Normalization distinguishes \textsf{unknown} from
\textsf{not\_\allowbreak applicable}: a backup-encryption deployment may
legitimately have no public-key key exchange, while a TLS deployment
with an unspecified key exchange has an unknown \emph{required} field.
Semantically invalid placements (e.g., ECDSA as key exchange) are
rejected with a note retained for analyst review. Every conditional
finding carries its supporting operational facts, assumptions, source
type, confidence, and a concrete verification request (for example,
capture a negotiated handshake or export the active certificate). A
system with no verified configuration receives an explicit
low-confidence placeholder so that it remains visible to the exposure
analysis instead of silently disappearing.

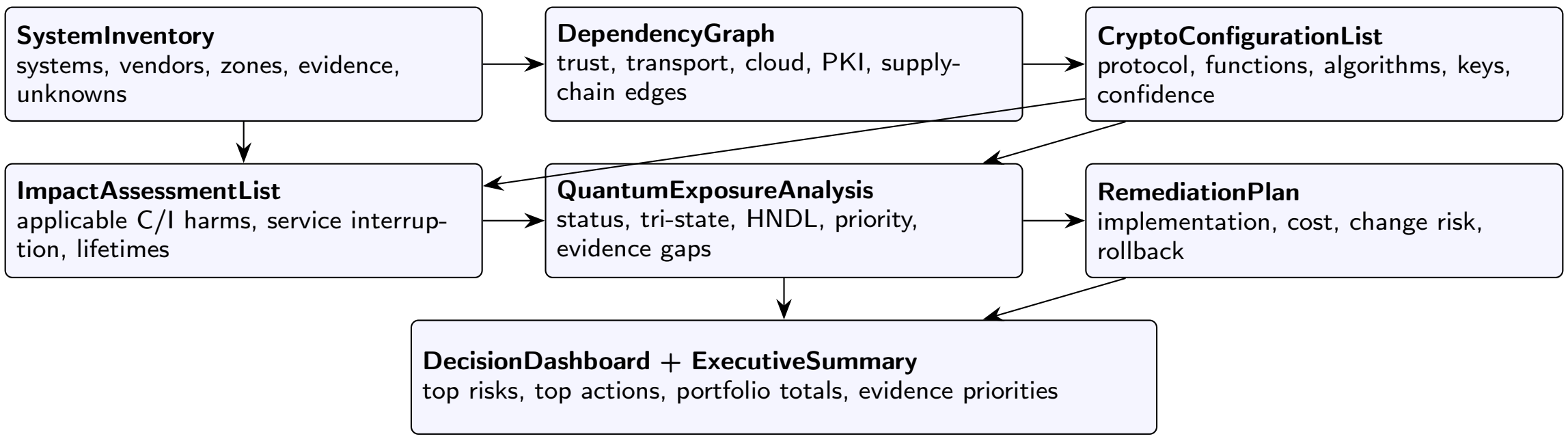
\begin{figure*}[pos=tbp]
\centering
\begin{tikzpicture}[
  art/.style={draw, rounded corners=2pt, fill=blue!4, align=left,
    font=\scriptsize, text width=44mm, minimum height=11mm},
  arr/.style={-{Stealth[length=2mm]}}, node distance=4mm and 6mm]
\node[art] (si) {\textbf{SystemInventory}\\systems, vendors, zones, evidence, unknowns};
\node[art, right=of si] (dg) {\textbf{DependencyGraph}\\trust, transport, cloud, PKI, supply-chain edges};
\node[art, right=of dg] (cc) {\textbf{CryptoConfigurationList}\\protocol, functions, algorithms, keys, confidence};
\node[art, below=of si] (ia) {\textbf{ImpactAssessmentList}\\applicable C/I harms, service interruption, lifetimes};
\node[art, below=of dg] (qe) {\textbf{QuantumExposureAnalysis}\\status, tri-state, HNDL, priority, evidence gaps};
\node[art, below=of cc] (rp) {\textbf{RemediationPlan}\\implementation, cost, change risk, rollback};
\node[art, below=of qe, text width=70mm] (dash) {\textbf{DecisionDashboard + ExecutiveSummary}\\top risks, top actions, portfolio totals, evidence priorities};
\draw[arr] (si) -- (dg); \draw[arr] (dg) -- (cc);
\draw[arr] (si) -- (ia); \draw[arr] (cc) -- (ia); \draw[arr] (cc) -- (qe); \draw[arr] (ia) -- (qe);
\draw[arr] (qe) -- (rp); \draw[arr] (qe) -- (dash); \draw[arr] (rp) -- (dash);
\end{tikzpicture}
\caption{Typed artifact model. Each stage produces a reviewable and
composable object; the accepted profile aggregates all of them with
issue counts and assumptions (schema summary in \ref{app:schema}).}
\label{fig:artifacts}
\end{figure*}

\subsection{Outputs}
The accepted profile includes the inventory, dependency graph, impact
assessments, cryptographic configurations, quantum exposure, remediation
plan, decision dashboard, executive summary, issue counts, and
assumptions and limitations. The prototype writes JSON for downstream
processing and Markdown plus a self-contained HTML dashboard for
analysts and managers; the raw JSON remains authoritative.

\section{Trustworthy Risk, Quantum-Exposure, and Remediation Methods}
\label{sec:methods}\label{sec:trustworthy}

The methods below define the rule-governed trust boundary of
\framework{}. Organization-specific configurations, harm scenarios, and
implementation plans can be generated and are therefore reviewed. Once
the relevant inputs are accepted, schema and referential validation,
normalization, algorithm classification, HNDL, high-watermark
aggregation, priority, fallback generation, issue derivation, and count
aggregation are deterministic and versioned.

\subsection{Cryptographic protection, organizational harm, and high watermark}
A cryptographic deployment is not assigned confidentiality, integrity,
and availability impacts mechanically. Instead, the assessment first
identifies the security service supplied by each cryptographic function.
Encryption and key establishment principally protect confidentiality;
message authentication, digital signatures, certificates, secure boot,
and firmware signing principally protect integrity, authenticity, or
trust. Some protocols combine services, but a function is assessed only
for the properties it actually provides. Availability is generally not a
direct property of a cryptographic algorithm. It is included only when a
causal path exists from compromise or loss of a cryptographic service to
system interruption for example, failed certificate validation
preventing a VPN from establishing, loss of a PKI blocking operator
login, or forged firmware causing a device outage. Availability risk
created by performing the migration is evaluated separately as
configuration-change risk in Section~\ref{sec:changerisk}.

For each deployment $d$, the LLM proposes one concise loss scenario for
each applicable dimension $x$ in $X_d\subseteq\{C,I,A\}$. Each scenario
must trace a causal chain
\[
\begin{aligned}
\text{cryptographic function} &\rightarrow \text{failure mode}\\
&\rightarrow \text{system effect} \rightarrow \text{SRP harm}.
\end{aligned}
\]
where SRP denotes CPS safety, reliability, and productivity. The record
contains the loss event, organizational harm, affected stakeholders,
impact level, evidence, assumptions, and protected-data lifetime. A
reviewer validates both applicability and severity before aggregation.
Impact levels map to an ordinal scale
\begin{equation}
\label{eq:rho}
\begin{aligned}
\rho(\textsf{unknown}) &= 0, & \rho(\textsf{low}) &= 1, &
\rho(\textsf{medium}) &= 2,\\
\rho(\textsf{high}) &= 3, & \rho(\textsf{critical}) &= 4.
\end{aligned}
\end{equation}
For an applicable dimension $x$ with reviewed scenario set $H_{d,x}$,
\begin{equation}
\label{eq:rx}
R_x(d) = \max_{h \in H_{d,x}} \rho(h).
\end{equation}
A non-applicable dimension is omitted rather than assigned a synthetic
low score. The organizational-harm high watermark is
\begin{equation}
\label{eq:hwm}
R_{\mathrm{org}}(d) = \max_{x\in X_d} R_x(d),
\end{equation}
normalized to a 0--100 score by $25R_{\mathrm{org}}(d)$. This is an
impact proxy, not an incident-likelihood estimate. The maximum is
intentionally conservative for CPS: a critical integrity path to unsafe
switching or a causal service-interruption path to lost grid visibility
must not be averaged away by lower consequences in other dimensions.

\subsection{Deterministic algorithm classification}
Algorithm~\ref{alg:classify} normalizes each stated mechanism and
assigns one of six categories, recognizing standardized and conventional
names for RSA, finite-field DH/DSA, ECDH/ECDSA, X25519/Ed25519, ML-KEM,
ML-DSA, SLH-DSA, predecessor names (Kyber, Dilithium, SPHINCS+), hybrid
groups, deprecated primitives, and symmetric/hash families. Two design
choices matter for trust. First, \emph{hybrid names are flagged, not
trusted}: a hybrid label proves intent, not security, so hybrid
deployments carry a warning that the classical component remains
Shor-vulnerable and the configuration must be verified. Second, the
classifier is a pure function: identical inputs yield identical
categories across runs, models, and providers.

\begin{algorithm}[tbp]
\footnotesize
\caption{\textsc{ClassifyAlgorithm}(mechanism $m$)}
\label{alg:classify}
normalize $m$ (case, separators)\;
\If{$m$ matches a post-quantum family (ML-KEM, ML-DSA, SLH-DSA, \ldots)}{
  \Return (\textsf{post\_quantum}, $\mathit{shor}{=}\mathrm{false}$, warnings)\;}
\If{$m$ matches a hybrid pattern (e.g., X25519MLKEM768)}{
  \Return (\textsf{hybrid\_transition}, $\mathit{shor}{=}\mathrm{false}$,
  \{``hybrid naming is not proof of secure configuration''\})\;}
\If{$m$ matches deprecated primitives (3DES, RC4, SHA-1, MD5)}{
  \Return (\textsf{deprecated\_classical}, $\mathit{shor}{=}\mathrm{false}$, warnings)\;}
\If{$m$ matches RSA / (EC)DH / (EC)DSA / EdDSA families}{
  \Return (\textsf{quantum\_vulnerable}, $\mathit{shor}{=}\mathrm{true}$, warnings)\;}
\If{$m$ matches symmetric or hash families (AES, SHA-2/3, \ldots)}{
  \Return (\textsf{symmetric\_review}, $\mathit{shor}{=}\mathrm{false}$, warnings)\;}
\Return (\textsf{unknown}, $\mathit{shor}{=}\mathrm{false}$, $\emptyset$)\;
\end{algorithm}

\subsection{Exposure status, tri-state verdicts, and false-safe
prevention}
\label{sec:tristate}
The exposure analyzer inspects only the public-key fields applicable to
each deployment (key exchange, public-key encryption, digital signature,
certificate/trust) plus deprecated symmetric or hash evidence. Each
deployment receives a status  
one of \textsf{vulnerable}, \textsf{not\_\allowbreak vulnerable},
\textsf{post\_\allowbreak quantum}, \textsf{hybrid}, or
\textsf{unknown}   and a tri-state verdict: if every
required public-key field is $\bot$ and no deprecated evidence exists,
the verdict is $\bot$ with low confidence and the rationale ``evidence
gap not inferred safe,'' and an evidence-gap issue plus a verification
action are generated. Deprecated symmetric or hash primitives count as
evidence: a 3DES/SHA-1 appliance is classified
\textsf{deprecated\_\allowbreak classical}, not unknown. A
symmetric-only deployment can be classified not vulnerable to Shor's
algorithm only when its applicable functions are established with
non-low confidence. Positive vulnerable evidence takes precedence over
remaining unknowns, which stay recorded as gaps; a deployment can thus
be vulnerable despite unknowns, but it can never be declared safe merely
because no vulnerable algorithm was extracted
(\ref{app:invariant}).

\subsection{HNDL via Mosca's inequality}
\label{sec:hndl}
Let $\ell_d$ be the protected-data lifetime (retention years), $\mu$ the
migration lead time, and $Q$ the organization-supplied planning horizon.
Following \citet{mosca2018}, the implemented rule is
\begin{equation}
\label{eq:mosca}
\mathrm{HNDL}(d) =
\begin{cases}
\mathrm{true}, & \text{Shor-vulnerable and } \ell_d + \mu \geq Q,\\
\bot, & \text{verdict } \bot \text{, or } \ell_d \text{ unknown},\\
\mathrm{false}, & \text{otherwise},
\end{cases}
\end{equation}
with configurable defaults $Q{=}10$ and $\mu{=}3$ years; $\mu{=}0$
recovers the simpler lifetime-only rule. The verdict is never
false-by-default: unknown exposure or unknown retention yields
$\bot$, not false.

\subsection{Migration priority}
Deployment sensitivity uses the reviewed organizational-harm high
watermark over applicable protection properties and any causal
system-level interruption consequence. The deterministic priority score
combines four weighted factors:
\begin{equation}
\label{eq:score}
P(d) = 100\bigl(0.40\,w_{\mathrm{cat}} + 0.25\,w_{\mathrm{sens}}
 + 0.15\,w_{\mathrm{exp}} + 0.20\,w_{\mathrm{time}}\bigr),
\end{equation}
where $w_{\mathrm{cat}}$ reflects the classification category,
$w_{\mathrm{sens}}$ the applicable organizational-harm high watermark,
$w_{\mathrm{exp}}$ Internet exposure, and $w_{\mathrm{time}}$ time pressure from
Eq.~\eqref{eq:mosca}'s slack. Scores map to bands
(low/medium/high/critical); verdict-$\bot$ deployments are floored at
medium so unknowns cannot sink to the bottom of the queue; and
deployments on shared dependencies are escalated one band (high
$\rightarrow$ critical), encoding the operational reality that a PKI or
signing service gates every dependent migration. The coefficients are
transparent engineering defaults, not universal empirical constants;
Section~\ref{sec:evaluation} specifies expert calibration and
sensitivity analysis.

\subsection{Cost and configuration-change risk}
\label{sec:changerisk}
Remediation cost is normalized by a high watermark across four planning
dimensions engineering/testing effort $C_e$ (discretized from
person-day estimates), hardware $C_h$, licensing $C_l$, and professional
services $C_p$ on the ordinal scale
$\textsf{unknown} < \textsf{low} < \textsf{medium} < \textsf{high} <
\textsf{very\_high}$:
\begin{equation}
\label{eq:cost}
C_{\mathrm{overall}}(d) = \max\{C_e, C_h, C_l, C_p\}.
\end{equation}
Exact currency estimates are not invented without procurement evidence;
the output records hardware and license descriptions, assumptions,
calendar time, and effort ranges. Configuration-change risk uses a
similar high watermark over implementation complexity $R_c$,
service-failure risk $R_f$, service-degradation risk $R_g$,
interoperability risk $R_i$, and rollback difficulty $R_r$:
\begin{equation}
\label{eq:crisk}
R_{\mathrm{change}}(d) = \max\{R_c, R_f, R_g, R_i, R_r\},
\end{equation}
together with maintenance-window need, expected downtime, failure
scenarios, mitigations, rollback steps, and service-validation tests.
This separates the security risk of delaying migration from the
operational risk of performing it. Failure and degradation scenarios in
this stage are explicitly traced to SRP outcomes such as loss of control
visibility, delayed restoration, unsafe fallback behavior, or reduced
throughput. They are not treated as evidence that the vulnerable
algorithm itself directly provides availability; they describe the
system-level consequences of a failed or disruptive change.

\subsection{Remediation semantics and deterministic fallbacks}
The LLM receives only remediation targets vulnerable deployments and
unknown deployments whose priority is high or critical and drafts a
concise implementation description, bounded steps, preconditions,
timeline, ownership, dependencies, verification, rollback, service
validation, cost inputs, and change-risk factors. Deterministic
fallback logic guarantees that a vulnerable target is never silently
omitted: missing items receive verification-first plans for unknowns and
hybrid-then-PQC plans for vulnerable key establishment or
signature/certificate functions, normalized through the same cost and
change-risk functions. Component-type mappings ML-KEM-768 for key
establishment \citep{fips203}, ML-DSA-65 for signatures and certificate
ecosystems \citep{fips204}, SLH-DSA or dual signing for slow-updating
firmware verifier fleets \citep{fips205}, hybrid groups for TLS/VPN
paths \citep{ietfHybrid} are planning defaults subject to protocol,
vendor, and interoperability constraints, and every recommendation
carries falsifiable verification steps (e.g., ``capture a handshake and
confirm the hybrid group was negotiated'').

\subsection{Issue derivation and decision dashboard}
\label{sec:issues}
Issues are derived from the artifact, deduplicated on
(deployment, type), and separated by kind: \emph{technical exposure
findings} (Shor-vulnerable deployment, configuration evidence gap, HNDL
exposure, deprecated cryptography), reviewed in the post-quantum
exposure stage, versus \emph{implementation and migration barriers}
(vendor support, interoperability, legacy platforms, certificate
lifecycle, testing, ownership, shared-dependency sequencing), reviewed
in the migration-strategy stage. An evidence gap already represented in
the exposure analysis is never counted again as a distinct barrier. The
deterministic dashboard and executive summary rank top risks by priority
and organizational harm, summarize top remediations, aggregate portfolio
effort and cost/change-risk counts, list evidence-collection priorities,
and report vulnerable, unknown, HNDL-true, and HNDL-unknown deployment
counts separately with
\textsf{classification\_\allowbreak evidence\_\allowbreak gap\_\allowbreak count},
\textsf{migration\_\allowbreak barrier\_\allowbreak count}, and
\textsf{unique\_\allowbreak open\_\allowbreak issue\_\allowbreak count}.
No generative call is needed for this aggregation.

\section{Human-Centered Review and Governance}
\label{sec:review}\label{sec:fivestage}

\subsection{Claim extraction and consequence-based review planning}
The shared review component does not treat a generated JSON object as a
single indivisible answer. A graph-specific extractor maps the candidate
artifact into claims entities, relationships, classifications, scores,
rationales, evidence links, assumptions, and recommendations identified
by stable claim IDs and artifact paths. Each claim carries the proposed
value, its evidence status, uncertainty notes, referenced identifiers,
and the reviewer question. This decomposition allows automated schema,
enumeration, referential-integrity, duplicate, conflict, evidence, and
cross-artifact checks to target the exact proposition that could be
wrong.

The review policy then assesses the consequence of an incorrect or
unsupported claim using the factors defined in
Section~\ref{sec:claimreview}. Policy risk supplies the default; a
claim-level override can raise or lower it when the local downstream
consequence differs. Validation failures, missing or conflicting
evidence, gold-standard mismatches when a benchmark is available, and
weak benchmark reliability can raise the route. Low-risk claims are
audit-only after automated validation, medium-risk claims are selected
by deterministic sampling (10\% by default) plus exception review, and
high-risk claims receive full review and a rationale requirement. A
high-risk or conflicting result can route to expert adjudication;
correction and evidence requests create a revision request associated
with the source node. Thus the review burden is determined by the
potential downstream consequence of error, not merely by output length
or model confidence.

For the present readiness profile, the graph policy rates the output as
high risk: an unsupported configuration can propagate into quantum
status and HNDL, an incorrect harm claim can change priority, and an
infeasible recommendation can misdirect procurement or jeopardize CPS
operations. The prototype therefore requires human review of all five
semantic claim groups described next. The underlying field values,
evidence, paths, and audit records remain available for drill-down even
though the interface presents a small number of cards.

\subsection{Five semantic review stages}
An initial prototype created one review card per finding or
recommendation, which produced more than twenty review decisions on a
single utility case and encouraged fatigue the opposite of calibrated
oversight \citep{parasuraman1997}. The current design groups claims into
five semantic stages (Figure~\ref{fig:review}) aligned with how security
consultants audit engagements:
\begin{enumerate}[leftmargin=*]
\item \textbf{System, asset, and dependency inventory}: completeness,
duplicates, zones, vendors, trust boundaries, shared dependencies.
\item \textbf{Cryptographic deployment inventory}: protocol and
function semantics, algorithms, certificates, key management,
confidence, unknowns.
\item \textbf{Organizational harm and connection risk}: scenario
realism, confidentiality/integrity applicability, causal
service-interruption consequences, SRP effects, stakeholders,
protected-data lifetime, and the high-watermark result.
\item \textbf{Post-quantum exposure}: vulnerable/hybrid/PQC/unknown
status, HNDL, priority, and the technical exposure findings.
\item \textbf{Implementation, cost, and change risk}: replacement
semantics, feasibility, cost drivers, service degradation, rollback,
ownership, migration barriers, and the executive summary.
\end{enumerate}
A reviewer can choose \emph{accept}, \emph{accept with correction},
\emph{reject}, \emph{unsupported}, \emph{request more evidence}, or
\emph{escalate}, and records a rationale. These actions carry different
meanings: ``unsupported'' indicates the available evidence cannot
sustain the claim; ``request more evidence'' identifies a recoverable
information gap; ``escalate'' routes a decision beyond the current
analyst's authority or expertise. Grouping reduces card count while
preserving the detailed atomic paths and generated values inside each
card, and each card carries an explicit reviewer question (e.g., ``Does
the inventory accurately capture the systems, applications, zones,
vendors, and critical connections?'').

\begin{figure*}[pos=tbp]
\centering
\begin{tikzpicture}[
  card/.style={draw, rounded corners=1.5pt, fill=orange!12, minimum width=31mm,
    minimum height=11mm, align=center, font=\scriptsize},
  act/.style={draw, rounded corners=1.5pt, fill=violet!8, align=center,
    font=\scriptsize, text width=62mm},
  arr/.style={-{Stealth[length=2mm]}}, node distance=3.5mm]
\node[card] (s1) {\textbf{Stage 1}\\Systems, assets,\\dependencies};
\node[card, right=of s1] (s2) {\textbf{Stage 2}\\Cryptographic\\deployments};
\node[card, right=of s2] (s3) {\textbf{Stage 3}\\Organizational\\harm};
\node[card, right=of s3] (s4) {\textbf{Stage 4}\\PQC exposure\\and HNDL};
\node[card, right=of s4] (s5) {\textbf{Stage 5}\\Remediation, cost,\\change risk};
\node[act, below=6mm of s3] (act) {accept $\mid$ accept with correction
$\mid$ reject $\mid$ unsupported $\mid$ request evidence $\mid$ escalate
\\ (rationale recorded to the audit trail)};
\draw[arr] (s1) -- (s2); \draw[arr] (s2) -- (s3);
\draw[arr] (s3) -- (s4); \draw[arr] (s4) -- (s5);
\foreach \s in {s1,s2,s3,s4,s5} \draw[arr, dashed] (\s.south) -- (act.north -| \s.south);
\draw[arr, dashed] (act.west) .. controls +(-24mm,0) and +(-4mm,-10mm) .. (s1.south west)
  node[pos=.25, below, font=\scriptsize] {revision loop};
\end{tikzpicture}
\caption{Five grouped human-review stages and available decision
actions. Review effort scales with semantic stages, not with the number
of findings.}
\label{fig:review}
\end{figure*}
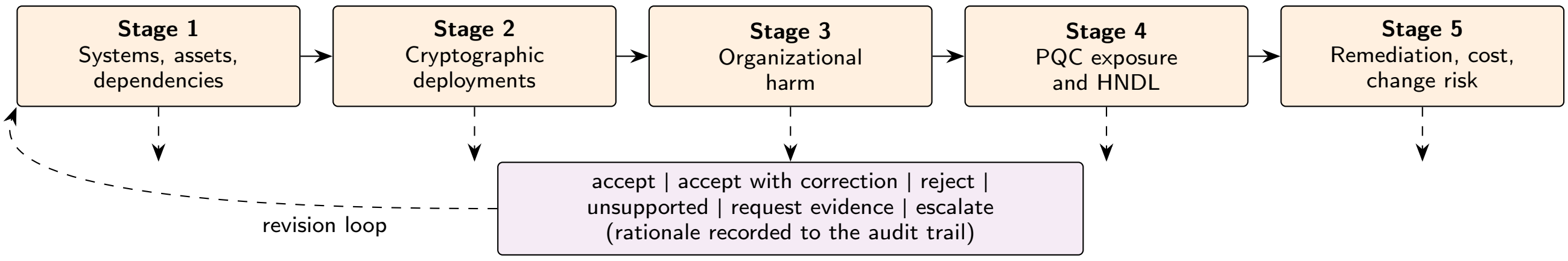

\subsection{Revision and evidence loop}
Review is not merely a final sign-off. A correction generates a revision
request associated with the extraction node; the framework re-extracts
the profile after applying instructions, and the accepted artifact
retains all review records. Crucially, the LLM revises only generative
sections: quantum exposure, issues, executive summary, and shared
dependencies are recomputed deterministically after every revision,
never edited by the model. Evidence requests can be routed back to the
adaptive interview or to integrations that collect certificates,
configuration exports, vendor documentation, or architecture diagrams.

\subsection{Human--AI interaction principles}
The design operationalizes established interaction guidelines
\citep{amershi2019}: \emph{make clear what the system can do} (each
question shows its category and rationale); \emph{support efficient
correction} (grouped stages localize errors to inventory, cryptography,
harm, exposure, or remediation); \emph{scope services when uncertain}
(unknown fields and evidence gaps are explicit rather than hidden in
prose); \emph{support dismissal and escalation} (reviewers are not
limited to approve/reject); and \emph{learn from user behavior
cautiously} (feedback is recorded as audit data, not used to retrain a
model automatically). The system intentionally avoids a single opaque
``trust score'': trust-relevant evidence is decomposed into source type,
confidence, unknown fields, deterministic status, reviewer decision, and
formula inputs, supporting calibrated reliance an analyst may accept a
deterministic RSA classification while rejecting an inferred product
configuration or requesting vendor evidence for a proposed hardware
upgrade \citep{leesee2004,bansal2021}.

\subsection{Governance mapping}
Table~\ref{tab:rmf} maps the implementation to NIST AI RMF functions
\citep{nistairmf}. The mapping is not a claim of compliance; it
identifies artifacts that can support governance.

\begin{table}[pos=tbp]
\centering
\footnotesize
\caption{Illustrative mapping to NIST AI RMF functions.}
\label{tab:rmf}
\begin{tabular}{@{}p{1.20cm}p{3.20cm}p{2.80cm}@{}}
\toprule
Function & Framework behavior & Evidence artifact\\
\midrule
Govern & Responsibility partition, review authority, provider configuration & policy, model config, review records\\
Map & CPS context, systems, dependencies, stakeholders, harms & inventory, dependency graph, harm scenarios\\
Measure & Unknown rate, false-safe tests, high-watermark formulas, latency/cost & test results, findings, scores, traces\\
Manage & Evidence requests, remediation, rollback, escalation, acceptance & issues, recommendations, decisions, accepted profile\\
\bottomrule
\end{tabular}
\end{table}

\subsection{Interface and workload considerations}
A command-line interface was sufficient for prototype iteration but is
not the intended production interface. A deployed system should show one
focused question or small batch at a time, allow evidence attachment,
provide progress, save and resume sessions, and present summary-first
reports. The evaluation protocol (Section~\ref{sec:evaluation}) measures
question count, completion time, corrections, evidence requests, review
duration, perceived workload, trust calibration, and whether reviewers
detect injected unsupported claims.

\section{Prototype Implementation}
\label{sec:prototype}

\subsection{Software architecture}
The prototype is implemented in Python as a native graph within a
stateful schema-orchestration repository. The graph framework
\citep{langgraph} provides typed state transitions, conditional routing,
checkpoint compatibility, and composition with a shared risk-based
review subgraph; Pydantic models define every generated and accepted
artifact; and a provider abstraction supports OpenAI-compatible,
Anthropic, Google, and local Ollama integrations. The graph folder is
intentionally modular: \texttt{constants.py} (graph, artifact, node
names, interview limits), \texttt{schema.py} (system, dependency,
cryptographic, harm, exposure, remediation, dashboard, and profile
models), \texttt{state.py}, \texttt{llm\_prompts.py} and
\texttt{human\_prompts.py}, \texttt{nodes.py} (LLM nodes plus
deterministic normalization, classification, scoring, merging, and
fallbacks), \texttt{scoring.py} (impact, cost, and change-risk high
watermarks), \texttt{review/} (five-stage extraction, flow registration,
policies), and \texttt{reporting.py} (JSON, Markdown, self-contained
HTML).

\subsection{Typed state and artifact validation}
Structured outputs are parsed directly into Pydantic models, catching
missing identifiers, invalid enumerations, negative effort estimates,
out-of-range scores, and malformed nested records before later nodes
consume them. The state schema explicitly declares every key the graph
writes including the review-request channel because undeclared keys
are silently dropped by the state engine. The profile schema carries a
version field; a future release should add formal schema migrations and
a persistent assessment envelope with assessment ID, timestamps,
model/provider metadata, and cryptographic rule-set version.

\subsection{Structured-output method and provider portability}
The implementation uses tool/function-calling structured output rather
than relying exclusively on strict provider JSON-schema modes, because
nested defaults and mapping fields can violate provider-specific strict
subsets; Pydantic validation remains the local contract. Provider
portability is useful for cost, privacy, and resilience, but it
introduces a validation obligation: model substitutions must be tested
for schema completion, unknown handling, and prompt sensitivity.

\subsection{Batched generation}
\label{sec:batching}
Large structured responses created the principal runtime bottleneck: an
early harm-assessment node sent every deployment in one call and
repeatedly reached an approximately 180-second read timeout, and the
remediation node showed the same pattern. The current implementation
partitions targets into environment-configurable batches (default two
deployments), passing each batch only the relevant systems,
relationships, configurations, findings, impacts, and issues; results
are merged with stable de-duplication and normalized deterministically
(Figure~\ref{fig:batching}; \ref{app:invariant} gives the pseudocode).
The number of batches is $\lceil n/b \rceil$ for $n$ targets and batch
size $b$. Small batches increase request count but reduce tail latency
and failure blast radius; the implementation is sequential to avoid
rate-limit surprises, and bounded concurrency is a future optimization.

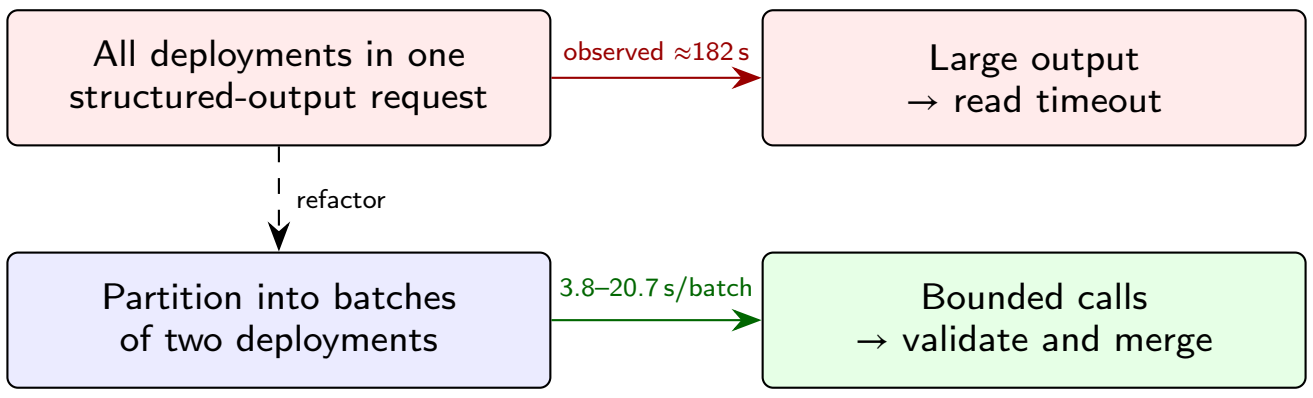
\begin{figure}[pos=tbp]
\centering
\resizebox{86mm}{!}{%
\begin{tikzpicture}[
  b/.style={draw, rounded corners=2pt, align=center, font=\scriptsize,
    minimum height=9mm, text width=34mm},
  arr/.style={-{Stealth[length=2mm]}}, node distance=4mm and 8mm]
\node[b, fill=red!8] (mono) {All deployments in one\\structured-output request};
\node[b, fill=red!8, right=14mm of mono] (to) {Large output\\$\rightarrow$ read timeout};
\node[b, fill=blue!8, below=7mm of mono] (batch) {Partition into batches\\of two deployments};
\node[b, fill=green!10, right=14mm of batch] (ok) {Bounded calls\\$\rightarrow$ validate and merge};
\draw[arr, red!60!black] (mono) -- node[above, font=\tiny] {observed $\approx$182\,s} (to);
\draw[arr, dashed] (mono) -- node[right, font=\tiny] {refactor} (batch);
\draw[arr, green!40!black] (batch) -- node[above, font=\tiny] {3.8--20.7\,s/batch} (ok);
\end{tikzpicture}}
\caption{Batched structured generation replaces one oversized request
with bounded requests and deterministic merging. Times are illustrative
development traces, not a controlled benchmark.}
\label{fig:batching}
\end{figure}

\subsection{Deterministic fallbacks}
A valid remediation must not disappear because a model omits it. After
batched results are merged, code checks that every vulnerable deployment
and every high- or critical-priority unknown deployment has a
recommendation; missing items receive conservative fallbacks
(verification-first for unknowns, hybrid-then-PQC for vulnerable key
establishment or signature/certificate functions) with generic
validation and rollback steps, normalized through the same cost and
change-risk functions.

\subsection{Reporting and reproducibility}
The accepted profile is written to
\texttt{pqc\_readiness\_\allowbreak assessment.json}; a Markdown report
supports version control, and a self-contained HTML dashboard provides
management-facing metrics, top risks and actions, cost and change-risk
badges, evidence priorities, implementation and rollback plans, and a
technical appendix. The prototype uses a pinned environment, editor
configuration, unit and integration tests, and a keyless deterministic
replay mode (\texttt{--demo}) that replays a scripted electric-utility
scenario through the complete graph interview, verification,
dependency filtering, deterministic analysis, and the five-stage review
engine without model access, so every artifact reported in
Section~\ref{sec:validation} can be regenerated exactly.

\section{Evaluation Methodology}
\label{sec:evaluation}\label{sec:methodology}\label{sec:benchmark}\label{sec:metrics}

The current prototype has source-level tests, a verified deterministic
replay, and a synthetic case study, but the adaptive, hybrid, and
human-centered design claims require controlled evidence. This section
defines a reproducible protocol and separates completed checks
(Section~\ref{sec:validation}) from planned experiments; no projected
numbers are reported.

\subsection{Research questions}
\textbf{RQ1 -- Discovery and inference quality.} Does proposing missing
assets/services, collecting deployed/likely/unknown/not-deployed labels,
and asking operational questions improve system and cryptographic-use
coverage relative to a one-shot LLM and a fixed questionnaire, while
reducing the need for operators to know algorithm names?
\textbf{RQ2 -- Trustworthy classification.} Does the deterministic PQC
layer reduce false-safe and inconsistent classifications relative to
LLM-only reasoning?
\textbf{RQ3 -- Consequence-based human review.} How do claim-risk
routing and five grouped review stages affect correction rate, evidence
requests, unsupported-claim detection, analyst workload, and final
artifact quality?
\textbf{RQ4 -- Decision quality.} How well do harm ratings, priorities,
implementation plans, cost bands, and change-risk bands agree with
expert judgments?
\textbf{RQ5 -- Scalability.} What are the latency, token, cost,
failure-rate, and quality trade-offs as inventory size, missingness,
batch size, and model provider vary?

\subsection{Benchmark cases}
We propose a benchmark of CPS organization scenarios from electric
utilities, healthcare IoT, smart manufacturing, transportation, and
smart buildings. Each case includes (i) a narrative organization
description of the kind an operator would give; (ii) a set of candidate
assets and services with adjudicated labels
(deployed/likely/unknown/not deployed); (iii) a hidden ground-truth or
expert-adjudicated graph of systems, dependencies, cryptographic
deployments, algorithms, key ownership, protected-data lifetimes,
applicable protection properties, SRP harms, and expected migration
actions, drawn from
sector-typical products and profiles (IEC~62351 gateways
\citep{iec62351}, DICOM/HL7 endpoints, OPC~UA servers, payment HSMs);
and (iv) a scripted answer policy that responds to interview questions
from the ground truth, including realistic evasions (``the vendor
manages that''), partial knowledge, and deliberately misleading vendor
claims for trustworthiness probes. Cases vary in completeness of
initial information, proportion of legacy and vendor-managed systems,
number of systems and deployments, prevalence of unknown or
contradictory fields, operational criticality and service-lifetime
distributions, and presence of hybrid or standardized PQC mechanisms.
Each case includes at least one deployment whose configuration is
genuinely unobtainable, so the honest verdict is \emph{unknown}. A
minimum useful study comprises 30--50 scenarios with at least five fully
adjudicated cases per domain and multiple degraded-information variants;
real organizational data must be de-identified, and synthetic cases
labeled as such.

The benchmark varies CPS constraints independently because they should
change the questions and the migration decision, not merely decorate the
scenario. Equipment lifetime and protected-data lifetime test whether
the interview asks about retention and HNDL; immutable trust anchors test
whether updateability and replacement are elicited; vendor-controlled
keys and cloud boundaries test custody and roadmap evidence; and safety-
or reliability-critical functions test causal harm and migration
sequencing. Product defaults are included as hypotheses paired with
both matching and deliberately divergent deployed configurations. A
correct system may use a default to choose the next evidence request,
but must not convert the hypothesis into a verified field without
deployment-specific support \citep{simoiu2021https}.

\subsection{Baselines and ablations}
Table~\ref{tab:conditions} lists the experimental conditions; each runs
across multiple LLM backends and repeated seeds to quantify
variability.

\begin{table}[pos=tbp]
\centering
\footnotesize
\caption{Proposed experimental conditions.}
\label{tab:conditions}
\begin{tabular}{@{}p{2.15cm}p{2.75cm}p{2.35cm}@{}}
\toprule
Condition & Description & Isolated question\\
\midrule
One-shot LLM & One prompt produces the complete assessment & Value of stateful decomposition\\
Fixed questionnaire & Same questions for every case & Value of adaptivity\\
Defaults-as-facts & Product defaults are inserted as deployed configurations & Cost of collapsing inference into evidence\\
Adaptive LLM only & Graph without deterministic PQC/scoring & Value of hybrid reasoning\\
No-review ablation & Full graph with auto-accept & Value of human review\\
Ungrouped review & One card per finding & Value of semantic grouping\\
No batching & Monolithic structured calls where feasible & Reliability/latency value of batching\\
\framework{} & Full adaptive, deterministic, reviewed workflow & End-to-end condition\\
\bottomrule
\end{tabular}
\end{table}

\subsection{Technical metrics}
Inventory is evaluated at system, dependency, deployment, and field
levels using precision, recall, and $F_1$ against adjudicated truth,
plus candidate-status accuracy, an unsupported-claim rate for generated
entities lacking evidence, and an operator-knowledge burden measure (the
fraction of questions requiring algorithm-level expertise). Conditional
configuration inference is scored separately for observed/reported and
inferred fields. We report a \emph{default-to-fact error rate}: the
fraction of product-default hypotheses incorrectly represented as
verified deployed configuration.
Unknown-state quality is measured by evidence-gap recall, the
\emph{unknown-preservation rate} (the fraction of genuinely unobtainable
fields reported as unknown rather than resolved by inference), and the
false-safe rate: with true status $s_d$, assessed status $\hat{s}_d$,
and at-risk set
$V = \{d : s_d \in \{\textsf{vulnerable}, \textsf{unknown}\}\}$,
\begin{equation}
\label{eq:falsesafe}
\mathrm{FSR} =
\frac{\#\{d \in V : \hat{s}_d = \textsf{not\_vulnerable}\}}{|V|}.
\end{equation}
PQC status, HNDL, priority band, and component mapping are scored
separately, on the tri-state domain, so a confident wrong verdict is
penalized more than an honest $\bot$. Ranking quality uses Spearman or
Kendall correlation with expert priority rankings and top-$k$ overlap;
harm, cost, and change-risk ratings use weighted agreement (quadratic
weighted $\kappa$) because categories are ordinal. Operational metrics
include questions per case, LLM calls, tokens, API cost, median and
tail latency per node, retry and schema-validation failure rates,
timeout rate, and accepted-artifact completion rate, with batch size
varied over $b \in \{1, 2, 4, 8, \text{all}\}$.

\subsection{Human-centered evaluation}
Participants should include OT/CPS security practitioners, cryptography
or PKI specialists, system engineers, and trained analysts. A
within-subject or counterbalanced study compares fixed versus adaptive
questioning, claim-risk routing versus uniform review, and grouped versus
ungrouped review. The study measures task completion time, questions the
operator cannot answer, corrections, evidence requests and unsupported
claims detected, NASA-TLX workload, calibrated trust and reliance measures
rather than generic satisfaction \citep{leesee2004,lai2023}, perceived
explanation usefulness, and the ability to identify intentionally
injected incorrect or unsupported claims. The protocol should include
operators who know products and operations but are not expected to know
cipher-suite or key-size terminology, allowing the study to test whether
function-first questioning actually bridges the vocabulary gap. A human-subject study
requires institutional ethics review or an exemption determination
before recruitment; no human-subject outcomes are claimed in the present
draft.

\subsection{Robustness and trustworthy-AI tests}
The system should be tested against contradictory descriptions,
incomplete architecture, incorrect or version-mismatched product
defaults, prompt-injection
text embedded in uploaded documents \citep{greshake2023}, vendor-name
ambiguity, model and provider changes, and repeated runs. A trustworthy
failure preserves unknowns, requests evidence, or escalates rather than
inventing certainty. Tests should explicitly verify that a default can
generate a hypothesis or evidence request but cannot establish the
deployed configuration. Inter-run consistency is reported at artifact
and field levels; deterministic transformations are expected to be
bitwise stable on identical accepted relevant inputs and rule versions,
whereas generative scenarios and narratives are evaluated for semantic,
not textual, consistency.

\subsection{Statistical analysis and reporting}
\label{sec:stats}
Continuous metrics are reported with confidence intervals and per-case
distributions, not only averages. Paired conditions support
non-parametric paired tests when normality is not defensible; effect
sizes and multiple-comparison corrections accompany $p$-values; expert
ratings require inter-rater agreement before aggregation. Model
version, prompts, temperature, batch size, retry policy, and execution
date are frozen or logged (\ref{app:repro}).

\subsection{Planned empirical evaluation}
\label{sec:evidenceplan}
The manuscript currently contains source-level validation, a verified
deterministic replay (Section~\ref{sec:trustverify}), and an
illustrative synthetic case; the following four evidence packages
complete the empirical claims and populate the templates of
\ref{app:templates}.

\begin{description}[leftmargin=*,style=unboxed]
\item[E1 -- Technical benchmark (RQ1, RQ2).] For every condition in
Table~\ref{tab:conditions} over the full scenario corpus: system,
dependency, deployment, and field-level precision, recall, and $F_1$;
candidate-status accuracy; operator-knowledge burden; unsupported-claim
rate; default-to-fact error rate; evidence-gap recall;
unknown-preservation rate;
false-safe rate per Eq.~\eqref{eq:falsesafe}; HNDL and status accuracy
on the tri-state domain; and priority-ranking agreement (Spearman,
top-$k$ overlap) against adjudicated truth. Reported as per-case
distributions with confidence intervals into
Table~\ref{tab:techtemplate}.
\item[E2 -- Human-centered study (RQ3, RQ4).] With recruited
practitioners after ethics approval or exemption: completion time,
unanswerable-question rate, correction count, evidence requests,
injected-claim detection rate,
NASA-TLX workload, and calibrated trust measures for fixed versus
adaptive questioning, consequence-based versus uniform review routing,
and grouped versus ungrouped review including the
timed review-effort comparison at the two card granularities of
Section~\ref{sec:revieweffort} plus quadratic-weighted $\kappa$
between expert judgments and the framework's harm, priority, cost, and
change-risk bands. Reported into Table~\ref{tab:humtemplate}.
\item[E3 -- Operational and scalability measurements (RQ5).] Per-node
latency (median and tail), token and API cost, retry,
schema-validation-failure, and timeout rates across the batch-size
sweep $b \in \{1, 2, 4, 8, \text{all}\}$, inventory sizes, and at
least two model providers, with inter-run consistency reported at
artifact and field level.
\item[E4 -- Calibration and sensitivity.] Sensitivity of priority
bands to the weights of Eq.~\eqref{eq:score} and of HNDL verdicts to
$\mu$ and $Q$ in Eq.~\eqref{eq:mosca}, with expert-calibrated
thresholds where bands disagree with adjudicated urgency.
\end{description}

E1, E3, and E4 can be run once the benchmark corpus is adjudicated.
E2 requires institutional review before recruitment.
Tables~\ref{tab:techtemplate} and~\ref{tab:humtemplate} are reserved for
the results of E1 and E2.

\section{Preliminary Engineering Validation and Synthetic Utility Case}
\label{sec:validation}\label{sec:casestudy}\label{sec:results}

This section reports only evidence supported by the implemented
prototype, its test suites, a replay with frozen accepted generative
artifacts, and development traces. It does not claim deployment
effectiveness in a real utility, general superiority over baselines, or
bitwise reproducibility of live LLM-generated scenarios.

\subsection{Source-level validation}
The validation suite covers syntax compilation, schema construction,
deterministic classification, scoring, fallback behavior, review
extraction, serialization, and report generation
(Table~\ref{tab:checks}); the readiness-graph package additionally
passes 67 unit and integration tests covering the tri-state schema,
HNDL semantics, dependency filtering, issue deduplication, and the
five-stage extractor. These checks validate internal consistency, not
the correctness of LLM-discovered inventories or expert agreement with
risk estimates.

\begin{table}[pos=tbp]
\centering
\footnotesize
\caption{Completed prototype validation.}
\label{tab:checks}
\begin{tabular}{@{}p{3.70cm}p{2.70cm}c@{}}
\toprule
Check & Expected property & Status\\
\midrule
Schema serialization & Complete profile and reports validate & Pass\\
Classical classification & RSA/ECDH map to vulnerable & Pass\\
PQC classification & ML-KEM/ML-DSA/SLH-DSA not falsely flagged & Pass\\
Hybrid recognition & Classical+PQC maps to hybrid, warned & Pass\\
Unknown semantics & Unknown IPsec gives null verdict/HNDL, not safe & Pass\\
Deprecated evidence & 3DES/SHA-1 classified deprecated, not unknown & Pass\\
HNDL logic & Vulnerable long-lived data triggers HNDL & Pass\\
Applicable-harm high watermark & Highest applicable causal severity governs & Pass\\
Cost normalization & Highest cost driver sets portfolio band & Pass\\
Change-risk normalization & Degradation can determine high watermark & Pass\\
Review extraction & Exactly five grouped claims & Pass\\
Report generation & JSON, Markdown, self-contained HTML & Pass\\
\bottomrule
\end{tabular}
\end{table}

\subsection{Synthetic electric-utility case}
The worked case models an electric-utility cooperative with a central
SCADA/EMS control center and representative substations. The
environment includes SEL RTACs and relays, DNP3 Secure Authentication
and IEC~61850, IEC~62351-protected telemetry, site-to-site IPsec over
fiber/MPLS with LTE backup, Cisco AnyConnect remote access with MFA and
a jump host, Microsoft AD~CS, Microsoft~365, an AWS-hosted
outage-management application, SQL databases, a public customer portal,
backup infrastructure, and vendor-signed firmware
(Figure~\ref{fig:topology}). The interview begins with a high-level
description and asks progressively narrower questions about products,
trust services, remote and vendor access, protected information,
retention, PKI, firmware signing, cloud scope, and operational
consequences. The case is intentionally incomplete: some vendor
algorithms, certificates, and trust anchors remain unknown, testing
evidence-gap behavior rather than maximizing apparent coverage.
Representative organizational-harm outcomes include critical integrity
and availability consequences for forged or unavailable control
communications, high confidentiality harm for operational and
engineering information, and critical integrity harm for firmware
signing; the high-watermark formula preserves the most severe
applicable consequence.

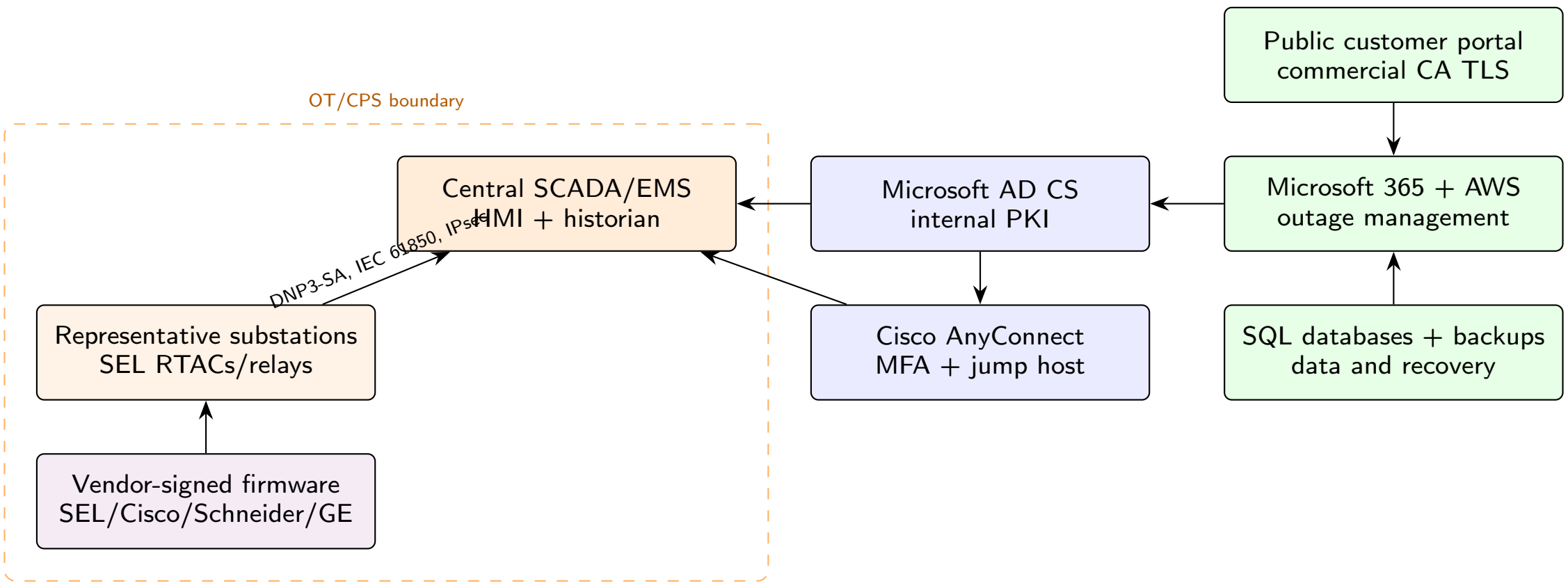
\begin{figure*}[pos=tp]
\centering
\begin{tikzpicture}[
  n/.style={draw, rounded corners=2pt, align=center, font=\scriptsize,
    minimum height=9mm, text width=30mm},
  arr/.style={-{Stealth[length=1.8mm]}}, node distance=4mm and 7mm]
\node[n, fill=orange!15] (scada) {Central SCADA/EMS\\HMI + historian};
\node[n, fill=orange!10, below left=5mm and 2mm of scada] (subs) {Representative substations\\SEL RTACs/relays};
\node[n, fill=violet!8, below=5mm of subs] (fw) {Vendor-signed firmware\\SEL/Cisco/Schneider/GE};
\node[n, fill=blue!8, right=of scada] (pki) {Microsoft AD CS\\internal PKI};
\node[n, fill=blue!8, below=5mm of pki] (vpn) {Cisco AnyConnect\\MFA + jump host};
\node[n, fill=green!10, right=of pki] (cloud) {Microsoft 365 + AWS\\outage management};
\node[n, fill=green!10, above=5mm of cloud] (portal) {Public customer portal\\commercial CA TLS};
\node[n, fill=green!10, below=5mm of cloud] (db) {SQL databases + backups\\data and recovery};
\draw[arr] (subs) -- node[above, sloped, font=\tiny] {DNP3-SA, IEC 61850, IPsec} (scada);
\draw[arr] (fw) -- (subs);
\draw[arr] (pki) -- (scada); \draw[arr] (pki) -- (vpn);
\draw[arr] (vpn) -- (scada);
\draw[arr] (cloud) -- (pki); \draw[arr] (portal) -- (cloud); \draw[arr] (db) -- (cloud);
\begin{scope}[on background layer]
\node[draw=orange!60, dashed, rounded corners=3pt, fit=(scada)(subs)(fw),
  inner sep=3mm, label={[font=\tiny, orange!70!black]above:OT/CPS boundary}] {};
\end{scope}
\end{tikzpicture}
\caption{Synthetic electric-utility CPS used to exercise discovery,
dependency, harm, PQC, and remediation stages. Product names are
illustrative test data, not claims about a real organization.}
\label{fig:topology}
\end{figure*}

\subsection{Verified trust-property replay}
\label{sec:trustverify}
A nine-deployment configuration of this scenario remote-access VPN,
IEC~62351 OT link, enterprise PKI, customer portal, firmware signing,
partner SFTP, a deprecated 3DES/SHA-1 backup appliance, an undocumented
vendor maintenance tunnel, and a hybrid ML-KEM pilot ships with the
framework as a keyless replay fixture. The fixture freezes the accepted
inventory, configuration, harm, and remediation inputs and reruns the
deterministic validation, classification, scoring, fallback,
aggregation, and review-extraction code, so the rule-governed artifact
below is reproducible without model access. The same organization
description has also been run live against a commercial LLM backend
through the full interview and review loop, but live narratives may vary.
Table~\ref{tab:findings} lists the
per-deployment verdicts with $Q{=}10$ and $\mu{=}3$ years;
Table~\ref{tab:execsummary} the computed executive summary. Every trust
property claimed for the deterministic components in
Sections~\ref{sec:methods}--\ref{sec:review} holds in the produced
artifact:

\begin{table*}[pos=tp]
\centering
\footnotesize
\setlength{\tabcolsep}{3.6pt}
\caption{Deterministic quantum-exposure findings for the verified replay
($Q{=}10$\,y horizon, $\mu{=}3$\,y migration lead). QV = quantum
vulnerable; $\bot$ = unknown (evidence gap).}
\label{tab:findings}
\begin{threeparttable}
\begin{tabular}{@{}llllcccr@{}}
\toprule
Deployment & Scenario & Stated cryptography & $\ell$ (y) & QV & HNDL & Priority & Conf.\\
\midrule
001 & Remote-access VPN & TLS 1.2/IKEv2, ECDH P-256, RSA-2048 & 7 & \ding{51} & \ding{51} & critical (98) & 0.9\\
002 & IEC 62351 OT link & TLS 1.2, ECDHE P-256, RSA-2048 & 15 & \ding{51} & \ding{51} & critical (91) & 0.9\\
003 & Enterprise PKI (AD CS) & RSA-2048 root/issuing CAs & 10 & \ding{51} & \ding{51} & critical (91) & 0.9\\
004 & Customer portal & TLS 1.3, ECDHE P-256, RSA-2048 & 7 & \ding{51} & \ding{51} & critical (98) & 0.9\\
005 & Firmware signing & RSA-3072 / SHA-256 & 20 & \ding{51} & \ding{51} & critical (91) & 0.9\\
006 & Partner SFTP & Curve25519, Ed25519 & 5 & \ding{51} & \ding{55} & critical (84) & 0.9\\
007 & Legacy backup & 3DES, SHA-1 (deprecated) & 10 & \ding{51}\tnote{a} & \ding{55} & critical (87) & 0.6\\
008 & Vendor tunnel & all fields unknown & 7 & $\bot$ & $\bot$ & critical (78)\tnote{b} & 0.2\\
009 & Hybrid PQC pilot & X25519MLKEM768, RSA-2048 & 3 & \ding{51}\tnote{c} & \ding{55} & high (58) & 0.9\\
\bottomrule
\end{tabular}
\begin{tablenotes}\footnotesize
\item[a] Category \textsf{deprecated\_\allowbreak classical}: replace independent of the quantum timeline.
\item[b] Unknown verdicts are floored at medium and scored on sensitivity, exposure, and time pressure; an internet-exposed unmonitored path into the OT DMZ scores high despite the unknown category.
\item[c] Hybrid flagged, not trusted: classical RSA-2048 signatures remain, and hybrid naming is recorded as unverified.
\end{tablenotes}
\end{threeparttable}
\end{table*}

\begin{table}[pos=tbp]
\centering
\footnotesize
\caption{Computed executive summary for the verified replay
(deterministic; honest unknown accounting).}
\label{tab:execsummary}
\begin{tabular}{@{}p{5.75cm}r@{}}
\toprule
Systems discovered / internet-exposed & 9 / 5\\
Cryptographic deployments & 9\\
Quantum-vulnerable deployments & 8\\
Unknown-exposure deployments & 1\\
HNDL-relevant / HNDL-unknown deployments & 5 / 1\\
Critical findings & 8\\
Migration recommendations & 6\\
Classification evidence gaps / migration barriers & 1 / 7\\
Unique open issues & 22\\
Shared dependencies & PKI (system-003)\\
Overall readiness / overall risk & low / critical\\
\bottomrule
\end{tabular}
\end{table}

\begin{enumerate}[label=(\arabic*),leftmargin=*]
\item \textbf{Unknown preservation.} The undocumented vendor tunnel
(deployment~008) exits the pipeline with verdict $\bot$, HNDL $\bot$,
status \textsf{unknown}, confidence 0.2, and an evidence-gap
issue not a fabricated configuration.
\item \textbf{Deprecated evidence is evidence.} The 3DES/SHA-1
appliance (deployment~007) is classified
\textsf{deprecated\_\allowbreak classical} with a replace-now
recommendation, despite all public-key fields being unknown.
\item \textbf{Hybrid flagged, not trusted.} The X25519\-MLKEM768 pilot
(deployment~009) is reported vulnerable (classical RSA-2048 signatures
remain) with a warning that hybrid naming is not proof of secure
configuration.
\item \textbf{HNDL follows Eq.~\eqref{eq:mosca} exactly.} With $Q{=}10$,
$\mu{=}3$: the SFTP link ($\ell{=}5$, $5{+}3<10$) is HNDL-false, the
five long-retention deployments ($\ell \in [7,20]$) are HNDL-true, and
the unknown-configuration tunnel is HNDL-$\bot$.
\item \textbf{Deterministic aggregation.} Shared dependencies contain
exactly the PKI (three validated incoming edges); an injected invalid
identifier and a self-loop in the proposed dependency set are filtered
and recorded as unresolved; issue counts separate 1 evidence gap and 7
migration barriers within 22 unique issues, with no double counting.
Because the rule-governed layer is pure, re-running it on the same
accepted relevant artifacts and rule version reproduces the deterministic
sections bit-for-bit. Re-running the complete live LLM workflow is not
claimed to reproduce identical scenarios or prose.
\end{enumerate}

\subsection{Reviewer effort}
\label{sec:revieweffort}
On this artifact, per-finding extraction yields 22 review cards (9
exposure findings, 6 recommendations, and per-issue claims), whereas the
five-stage extractor yields exactly 5 cards regardless of finding
count a $4.4\times$ reduction that grows with estate size, since cards
scale with stages rather than findings. Timed reviewer studies
quantifying decision quality at the two granularities are part of the
human-centered evaluation.

\subsection{Illustrative execution behavior}
During development, monolithic structured-output calls for harm
assessment and remediation repeatedly reached approximately 181--182
seconds and failed with a read timeout. After batching two deployments
per call, representative harm batches completed in approximately
3.8--7.7 seconds and remediation batches in approximately 16.6--20.7
seconds, with 14--18 batches per stage in observed synthetic runs
(Figure~\ref{fig:batching}). These numbers are trace observations from
iterative development, not a controlled benchmark: prompts, service
load, model version, input case, and network conditions were not held
constant. They nevertheless support a concrete engineering conclusion:
decomposing large structured generations bounds individual request size
and prevents one oversized response from blocking the workflow. A
formal evaluation will report distributions, token counts, cost, and
quality as specified in Section~\ref{sec:evaluation}.

\subsection{What the preliminary evidence does and does not establish}
The prototype demonstrates that a complete graph can collect sparse
organizational input, produce typed artifacts, keep unknowns explicit,
execute deterministic PQC logic with the false-safe invariant, survive
large structured-output stages through batching, support five grouped
review cards with the full action vocabulary, and generate machine- and
human-readable outputs and that the claimed rule-governed trust
properties hold on a replayable end-to-end artifact with frozen accepted
generative inputs. It does not yet establish inventory
accuracy against ground truth, expert agreement, usability, trust
calibration, or cost-estimation validity; those claims require the study
in Section~\ref{sec:evaluation}.

\section{Discussion}
\label{sec:discussion}

\subsection{Why adaptive discovery matters}
The practical obstacle to PQC migration is often not choosing between
standardized algorithms but learning where cryptography exists and who
controls it. A fixed questionnaire either becomes shallow or burdens
every organization with irrelevant detail; a one-shot LLM can generate a
coherent report but provides little control over missing information and
can confound assumptions with facts. The adaptive graph creates an
explicit information-acquisition process. From minimal input it proposes
candidate assets and services; the operator marks each as deployed,
likely deployed, unknown, or not deployed; and subsequent questions ask
about products, users, protected functions, key custody, and operational
consequences. This is especially useful where system owners know which
VPN, relay, cloud service, or backup platform they use but not cipher
suites. The model can infer that a path performs tunnel key
establishment, server authentication, or firmware integrity before any
algorithm name is known, and can then request the certificate,
handshake, configuration export, or vendor documentation needed to
resolve the field.

Product inference is deliberately conditional. Defaults differ across
versions, operating-system packages, providers, and operator changes;
empirical HTTPS studies show that defaults can be suboptimal and that
provider-managed and individually configured systems have materially
different security postures \citep{simoiu2021https}. Accordingly, a
default may motivate a hypothesis and verification plan but never
independently establish the deployed configuration. Unknowns therefore
survive into the final artifact, with the operational evidence,
assumptions, and conditional findings that explain why the field remains
unverified. The LLM bridges vocabulary without being granted final
security authority.

\subsection{Trustworthiness through division of labor}
The architecture illustrates a broader design pattern for trustworthy
generative AI in cybersecurity: open-ended models where context,
language, and scenario synthesis are valuable; deterministic code where
stable semantics and auditable formulas exist; humans arbitrating local
truth and operational acceptability. None of these layers is sufficient
alone deterministic code cannot infer undocumented organizational
context, LLMs cannot guarantee cryptographic correctness, and humans
cannot efficiently enumerate every dependency without assistance. The
pattern also limits the damage of model variation. A model may propose a
different harm scenario or omit an implementation step, and those
generative outputs must be reviewed; it cannot, however, redefine RSA as
post-quantum, convert unknown into safe, or change a high-watermark
formula without a code change. After any reviewer-requested revision,
the rule-governed sections are recomputed from the accepted inputs.
Reproducibility is therefore scoped to deterministic validation,
classification, scoring, aggregation, and fallbacks under fixed rule
versions, not to verbatim equality of live LLM narratives. Conversely, a
deterministic result is not automatically operationally valid: a
reviewer may reject an inferred certificate or identify a vendor
constraint that changes the plan.

\subsection{Risk of change as a first-class outcome}
Security roadmaps often rank vulnerabilities without representing the
hazards of remediation. CPS migration can fail because of
certificate-size limits, firmware incompatibility, CPU or memory
constraints, unavailable maintenance windows, protocol downgrade,
trust-store behavior, or vendor licensing. By placing cost and
configuration-change risk next to security risk, \framework{} supports a
more realistic decision: a critical but high-risk change may require a
lab pilot, parallel trust hierarchy, dual-certificate period, phased
rollout, and tested rollback rather than immediate replacement. The
qualitative high-watermark formulas are intentionally interpretable;
they may be conservative and their thresholds require calibration, but
every input is visible, and probabilistic or multi-criteria decision
models can be added later without changing the artifact boundaries.

\subsection{Scalability and granularity}
Batching addresses request size but not over-granularity: a
multi-substation scenario can yield dozens of deployments if every
protocol function becomes a separate record useful for technical
analysis, overwhelming for management reporting. Future work should
define a consolidation layer that groups equivalent deployments by
product, configuration, trust domain, and remediation action while
retaining site-level exceptions, presenting perhaps 8--12 use classes
with drill-down. Bounded parallel batch execution, caching of stable
intermediate artifacts, resumable checkpoints, and evidence updates
without rerunning unrelated nodes are similarly important for
deployment.

\subsection{Generalization beyond PQC}
Although the deterministic engine is PQC-specific, the architecture
generalizes to other security transitions and CPS assessment tasks:
certificate-lifecycle review, crypto-agility maturity, zero-trust
migration, vendor-access assessment, software and firmware supply-chain
risk, and identity and access mapping. The reusable elements are
adaptive evidence acquisition, typed artifacts, hybrid reasoning, staged
review, and operational change-risk analysis.

\subsection{Research opportunities}
Question selection can be optimized by expected information gain or
expected reduction in decision uncertainty; confidence can be calibrated
against field accuracy rather than inherited from a model label; expert
corrections can be analyzed to identify systematic model failure without
retraining on sensitive data; review-card sampling can adapt to impact,
uncertainty, and reviewer expertise; and cost and change-risk estimates
can be learned from completed migration projects while retaining
interpretable factor-level outputs.

\section{Limitations, Threats to Validity, Ethics, and Security}
\label{sec:limitations}

\paragraph{Current evidence limitations}
The implementation has not yet been evaluated against a multi-domain
ground-truth corpus or in a completed human-subject study. The
electric-utility case is synthetic and cannot establish real-world
accuracy or organizational benefit; development runtimes are
illustrative traces, not a controlled benchmark. Empirical claims are
therefore limited to source-level tests, the verified deterministic
replay of Section~\ref{sec:trustverify}, end-to-end behavior observed
during development, and the documented failure-to-batching engineering
change.

\paragraph{Construct validity}
Applicable-harm high watermarks represent severity, not probability;
availability is included only when a causal service-interruption path is
identified. Priority scores
combine design-chosen coefficients and are not actuarial risk; cost and
change-risk bands are planning aids, not quotations. The HNDL rule now
includes migration lead time, but its default $\mu$ and the priority
weights encode expert judgment; expert calibration and sensitivity
analysis over these parameters are part of the benchmark design and are
necessary before operational adoption. Discovery quality is bounded by
what the interviewed operator knows: \framework{} makes ignorance
explicit rather than eliminating it, and integration with
network-derived evidence (TLS observation, CBOM ingestion
\citep{cyclonedx}) is future work. The framework assesses cryptographic
exposure, not implementation vulnerabilities: a correctly classified
ML-KEM deployment can still be misconfigured.

\paragraph{LLM validity and model drift}
Generated inventories and harm scenarios may reflect product stereotypes
rather than deployed facts; provider updates can change behavior; and
structured schemas prevent malformed shape but not semantically wrong
content. Evidence and assumption fields, explicit unknowns, staged
review, frozen model metadata, and regression cases mitigate these risks
without eliminating them. A production release should version prompts
and rule sets, record model identifiers, and rerun acceptance tests when
providers change.

\paragraph{Human factors}
Five grouped cards reduce fatigue relative to one card per claim but may
hide field-level errors if reviewers skim; conversely, detailed values
may overload non-specialists. Interface studies must determine the
balance of summary and drill-down, and reviewers should be trained that
evidence quality and local configuration matter more than fluent
rationale, since explanations can induce overconfidence
\citep{bansal2021,lai2023}.

\paragraph{Security and privacy of the assessment pipeline}
The readiness artifact is itself sensitive: it is a map of an
organization's weakest cryptography. Architecture descriptions,
certificates, product versions, trust relationships, and vendor access
require data minimization, redaction, access control, encryption,
retention limits, and provider-contract review; production deployments
may require local or approved models and must not write full prompts or
outputs to broad logs by default. Uploaded evidence is treated as
untrusted input and isolated from control instructions to mitigate
prompt injection \citep{greshake2023}; free text never directly
determines verdicts, and residual injection risk against the generative
stages is bounded by human verification of everything they produce. The
prototype does not execute changes against production systems, and the
keyless replay mode allows methodology sharing without disclosing any
real artifact.

\paragraph{Ethics and dual use}
A detailed cryptographic inventory could aid defenders or adversaries;
reports should be shared on a need-to-know basis. Scenario datasets are
synthetic and labeled as such; real CPS diagrams require organizational
authorization; expert-evaluation sessions collect effort and rating data
under informed consent after ethics review or exemption. Human
reviewers remain accountable for migration decisions, and
vendor-specific claims should be verified before publication or
procurement.

\paragraph{External validity}
The state graph and artifact model are domain-general, but prompts and
harm examples were developed around critical infrastructure; healthcare,
transportation, manufacturing, and smart-building deployments may
require additional categories, regulatory contexts, and safety models.
Cross-domain evaluation is part of the benchmark plan.

\section{Conclusion}
\label{sec:conclusion}

Post-quantum migration in cyber-physical systems is an organizational
discovery and decision problem as much as an algorithm-selection
problem: operators cannot protect an inventory they do not have.
\framework{} addresses this gap with an adaptive interview, typed system
and cryptographic artifacts, explicit evidence and unknowns,
deterministic PQC and risk semantics, five-stage human review with a
full action vocabulary, and remediation planning that includes cost,
interoperability, service degradation, and rollback. Its central
trustworthiness principle is a division of labor: language models ask
and contextualize, deterministic software classifies and aggregates, and
human analysts validate and authorize. Unknown configurations are never
labeled safe, HNDL findings follow Mosca's inequality over retention and
migration lead time, harm is tied to concrete cryptographic uses,
security urgency is presented alongside the operational risk of change,
and batching with deterministic fallbacks makes the prototype robust to
large structured-output stages.

Source-level tests, a verified deterministic replay in which every
claimed trust property holds on a reproducible end-to-end artifact, and
a synthetic electric-utility case establish implementability but not
field effectiveness. The next step is the multi-domain benchmark and
expert human-centered evaluation defined in this paper evidence
necessary to determine whether adaptive elicitation improves
cryptographic inventory coverage, whether staged review calibrates
reliance, and whether the resulting priorities and remediation plans
improve real CPS migration decisions. We see this division of
labor generative breadth for elicitation and drafting, deterministic
rules for verdicts, and human authority at semantic checkpoints as a
template for trustworthy AI assistance in security assessment beyond the
post-quantum transition.

\FloatBarrier
\appendix

\section{Artifact Schema Summary}
\label{app:schema}
Table~\ref{tab:schema} summarizes the principal profile artifacts; the
authoritative implementation is the typed schema in the software
artifact. Listing~\ref{lst:deployment} shows an illustrative deployment
record.

\begin{table*}[pos=tp]
\centering
\footnotesize
\caption{Principal accepted-profile artifacts.}
\label{tab:schema}
\begin{tabular}{@{}p{3.35cm}p{11.25cm}@{}}
\toprule
Artifact & Selected fields and purpose\\
\midrule
SystemInventory & Organization name/type; systems with IDs, names, types, purpose, zone, Internet exposure, vendor, evidence, assumptions; unresolved questions.\\
DependencyGraph & Directed source-to-target dependencies with type, description, criticality, evidence/assumptions; deterministically derived shared dependencies.\\
CryptoConfigurationList & Deployment and system IDs; scenario/product; cryptographic functions; protocol, key exchange, public-key encryption, certificate, signature, symmetric, hash, key management; source, confidence, evidence, assumptions, unresolved configurations.\\
ImpactAssessmentList & Per-deployment C/I/A scenario objects; protected-data lifetime; deterministic high-watermark rating and score.\\
QuantumExposureAnalysis & Status, vulnerable components, nullable quantum-vulnerable and HNDL fields, verification requirement, priority, rationale, and issues.\\
RemediationPlan & Replace/with mappings; strategy; implementation steps; preconditions; horizon; owner; cost estimate; change risk; verification, rollback, and service-validation plans; barriers and residual risks.\\
DecisionDashboard & Top risks and remediations; portfolio totals; configuration-change warnings; evidence-collection priorities.\\
ExecutiveSummary & System/deployment counts; vulnerable, unknown, PQC, hybrid, HNDL-true, and HNDL-unknown counts; gap and barrier counts; readiness/risk; top actions; summary text.\\
\bottomrule
\end{tabular}
\end{table*}

\begin{lstlisting}[style=jsonstyle,
caption={Illustrative cryptographic deployment artifact.},
label={lst:deployment}]
{
  "deployment_id": "vpn-substation-class",
  "system_id": "site-to-site-vpn",
  "scenario": "Substation-to-control-center IPsec",
  "application_or_product": "Cisco IPsec gateways",
  "protocol": "IKEv2/IPsec",
  "key_exchange": "ECDH P-256",
  "certificate_or_pki": "RSA-2048 X.509",
  "digital_signature": "RSA/SHA-256",
  "symmetric_cipher": "AES-256-GCM",
  "hash_or_mac": "SHA-256",
  "configuration_source": "operator response",
  "confidence": "medium",
  "evidence": ["site-to-site IPsec protects routed OT traffic"],
  "assumptions": ["representative profile; export required"]
}
\end{lstlisting}

\section{Invariants and Batched Generation}
\label{app:invariant}
The implementation maintains the following invariant for every
deployment $d$:
\begin{equation}
\label{eq:invariant}
\begin{split}
&\exists \text{ required public-key field of } d \text{ that is unknown}\\
&\qquad\Longrightarrow\; \mathrm{status}(d) = \textsf{unknown},
\end{split}
\end{equation}
unless a vulnerable component is positively identified, in which case
the positive evidence takes precedence while remaining unknown fields
stay recorded as evidence gaps. A deployment may therefore be vulnerable
despite unknowns, but it cannot be declared safe solely because no
vulnerable algorithm was extracted. Algorithm~\ref{alg:batch} gives the
bounded batch generation and deterministic merge used for harm and
remediation stages.

\begin{algorithm}[!tbp]
\footnotesize
\caption{Bounded batch generation and deterministic merge}
\label{alg:batch}
\KwIn{target list $T$, batch size $b$, structured schema $\Sigma$}
$O \leftarrow [\,]$\;
\For{$j = 1$ \KwTo $\lceil |T|/b \rceil$}{
  $B \leftarrow T[(j-1)b : jb]$;\quad
  $C \leftarrow \textsc{RelevantContext}(B)$\;
  $Y \leftarrow \textsc{StructuredLLM}(C, \Sigma)$;\quad
  validate $Y$ and append to $O$\;}
$O \leftarrow \textsc{StableDeduplicate}(O)$;\quad
$O \leftarrow \textsc{NormalizeAndFallback}(O, T)$\;
\KwOut{$O$}
\end{algorithm}

\section{Reproducibility Record and Result Templates}
\label{app:repro}\label{app:templates}
Each reported run archives: the source commit and schema/rule-set
version; model provider, exact model identifier, date, temperature,
timeout, retry policy, and structured-output method; prompt files and
batch-size variables; scenario input, evidence attachments, and
redaction procedure; raw typed artifacts before and after review;
reviewer decisions and rationales; node-level latency, token usage,
error and retry counts, and API cost; and the final JSON, Markdown, and
HTML reports. Tables~\ref{tab:techtemplate} and~\ref{tab:humtemplate}
are the result templates to populate before final submission.

\begin{table*}[pos=tp]
\centering
\footnotesize
\caption{Main technical evaluation table to populate.}
\label{tab:techtemplate}
\begin{tabular}{@{}lcccccc@{}}
\toprule
Condition & \begin{tabular}{@{}c@{}}Sys.\\$F_1$\end{tabular} &
\begin{tabular}{@{}c@{}}Depl.\\$F_1$\end{tabular} &
\begin{tabular}{@{}c@{}}False-\\safe\end{tabular} &
\begin{tabular}{@{}c@{}}HNDL\\acc.\end{tabular} &
\begin{tabular}{@{}c@{}}Med.\\time\end{tabular} &
\begin{tabular}{@{}c@{}}API\\cost\end{tabular}\\
\midrule
One-shot LLM & TBD & TBD & TBD & TBD & TBD & TBD\\
Fixed questionnaire & TBD & TBD & TBD & TBD & TBD & TBD\\
Adaptive LLM-only & TBD & TBD & TBD & TBD & TBD & TBD\\
\framework{} no review & TBD & TBD & TBD & TBD & TBD & TBD\\
\framework{} full & TBD & TBD & TBD & TBD & TBD & TBD\\
\bottomrule
\end{tabular}
\end{table*}

\begin{table*}[pos=tp]
\centering
\footnotesize
\caption{Human-centered evaluation table to populate.}
\label{tab:humtemplate}
\begin{tabular}{@{}p{2.6cm}cccc@{}}
\toprule
Condition & \begin{tabular}{@{}c@{}}Compl.\\time\end{tabular} &
Corr. & \begin{tabular}{@{}c@{}}Evid.\\req.\end{tabular} &
\begin{tabular}{@{}c@{}}Workload/\\trust\end{tabular}\\
\midrule
Fixed + final review & TBD & TBD & TBD & TBD\\
Adaptive + ungrouped & TBD & TBD & TBD & TBD\\
Adaptive + five-stage & TBD & TBD & TBD & TBD\\
\bottomrule
\end{tabular}
\end{table*}

\FloatBarrier

\ifx\submissionmode\arxivmode
  \section*{Acknowledgement}
  \FundingStatement
\fi



\section*{Declaration of generative AI in scientific writing}
During the preparation of this work the authors used large language models to
assist with code prototyping and editing suggestions. After using these
tools, the authors reviewed and edited the content as needed and take full
responsibility for the content of the published article.

\ifx\submissionmode\arxivmode\printcredits\fi
\FloatBarrier

\bibliographystyle{cas-model2-names}
\bibliography{refs}

\fi 
\end{document}